\documentclass[lettersize,journal]{IEEEtran}
\usepackage{amsmath,amsfonts}
\usepackage{array}
\usepackage{booktabs}
\usepackage{tabularx}
\usepackage{textcomp}
\usepackage{stfloats}
\usepackage{url}
\usepackage{graphicx}
\usepackage{multirow}
\usepackage[table,dvipsnames]{xcolor}
\usepackage{cite}
\usepackage[hidelinks]{hyperref}
\usepackage{enumitem}
\newcommand{\JSTS}{\mathrm{JSTS}}

\begin{document}
\bstctlcite{TIFSrefcontrol}

\title{Revisiting Backdoor Evaluation: A Joint Framework for Assessing the Stealthiness and Cross-Domain Transferability of Backdoor Attacks}

\author{Le~Yang, Dongru~Wu, Huajie~Chen, Chenhao~Lin, Yang~Zhang,
Qian~Wang,~\IEEEmembership{Fellow,~IEEE}, and~Chao~Shen,~\IEEEmembership{Fellow,~IEEE}%
\thanks{Le Yang, Dongru Wu, Chenhao Lin, and Chao Shen are with the Faculty of Electronic and Information Engineering, Xi'an Jiaotong University, Xi'an 710049, China (e-mail: yangle15@xjtu.edu.cn; wudongru@stu.xjtu.edu.cn; linchenhao@xjtu.edu.cn; chaoshen@xjtu.edu.cn).}%
\thanks{Huajie Chen is with the Faculty of Data Science, City University of Macau, Macao, China (e-mail: hjchen@cityu.edu.mo).}%
\thanks{Yang Zhang is with the CISPA Helmholtz Center for Information Security, 66123 Saarbr\"{u}cken, Germany (e-mail: zhang@cispa.de).}%
\thanks{Qian Wang is with the School of Cyber Science and Engineering, Wuhan University, Wuhan 430072, China (e-mail: qianwang@whu.edu.cn).}%
\thanks{\textit{(Corresponding authors: Huajie Chen; Chao Shen.)}}}

\markboth{IEEE Transactions on Information Forensics and Security}%
{Yang \MakeLowercase{\textit{et al.}}: Revisiting Backdoor Evaluation}

\maketitle

\begin{abstract}
Backdoor attacks threaten deep neural networks by inducing targeted misclassifications while preserving benign performance. As defenses against such attacks advance, extensive research has focused on detection stealthiness, while recent work has moved beyond the training distribution to examine cross-domain transferability. However, existing studies typically evaluate these two dimensions in isolation and thus cannot reliably capture practical backdoor risks under natural distribution shifts, which commonly occur in real-world deployments. To address this limitation, we propose a unified three-stage framework that jointly assesses backdoor stealthiness and transferability. Specifically, it first verifies backdoor formation in the source domain, then evaluates stealthiness using diverse backdoor detectors, and finally measures cross-domain transferability on target-domain inputs with the trained model and trigger held fixed. We further introduce the Joint Stealthiness--Transferability Score (JSTS) to summarize joint performance. Our experiments across two natural distribution shifts, eight backdoor attacks, and three neural network architectures show that greater stealthiness does not necessarily imply stronger joint performance. In particular, conventional attacks can outperform some recent attacks designed for stealth. We also observe an overall negative association between source-domain stealthiness and cross-domain transferability. These findings highlight the need to reassess backdoor attacks by considering stealthiness and transferability jointly rather than in isolation.
\end{abstract}


\section{Introduction}

\IEEEPARstart{A}{s} deep neural networks are increasingly deployed in practical applications, backdoor attacks have become a serious security threat~\cite{gu2019badnets,li2024backdoorsurvey}. Such attacks embed hidden malicious behavior into a model such that it behaves normally on benign inputs but maps inputs containing a trigger to an attacker-specified target class. To assess this threat, prior studies commonly measure clean accuracy and attack success rate (ASR) under the training distribution~\cite{gu2019badnets,li2024backdoorsurvey}. With advances in backdoor defenses~\cite{goldblum2023datasetsecurity}, achieving high ASR alone is no longer sufficient for an attack to succeed, and detection stealthiness has therefore become a key evaluation criterion~\cite{qi2023adaptive,qiu2024belt}. In parallel, another line of research has moved beyond the training distribution to investigate backdoor transferability across different tasks and data domains~\cite{yao2019latent,liang2025domainshift}.

\begin{figure}[!t]
    \centering
    \includegraphics[width=\columnwidth]{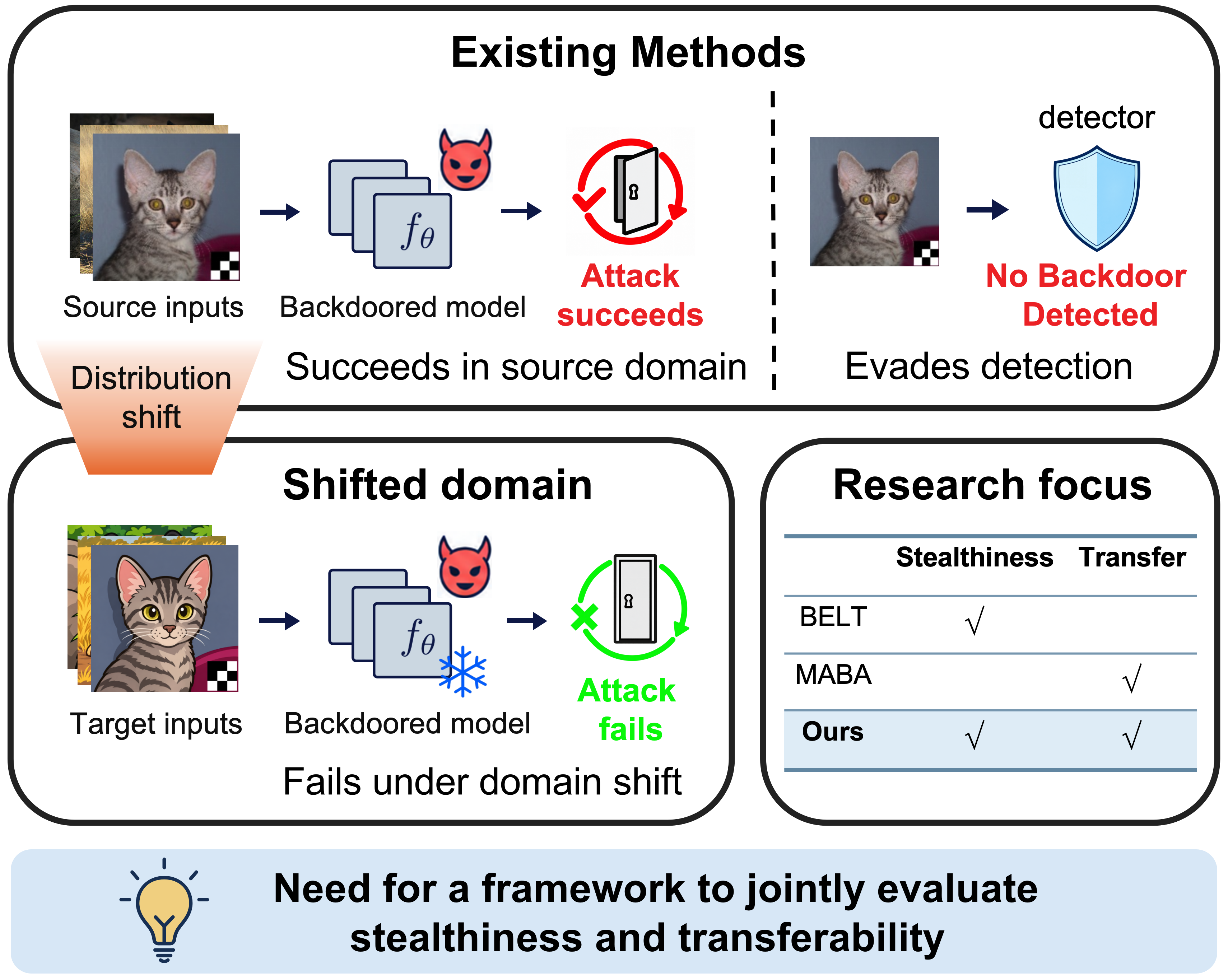}
    \caption{Motivation for jointly evaluating backdoor stealthiness and cross-domain transferability. Existing methods primarily focus on source-domain attack effectiveness and detection stealthiness. However, distribution shifts in real-world deployment may substantially weaken or even disrupt established backdoor behavior. As shown in the lower-right panel, BELT~\cite{qiu2024belt} emphasizes defense evasion. MABA~\cite{liang2025domainshift} studies cross-domain backdoor generalization. A unified framework is therefore needed to jointly evaluate source-domain stealthiness and cross-domain transferability.}
    \label{fig:joint_motivation}
\end{figure}

However, existing work typically evaluates detection stealthiness and cross-domain transferability in isolation, resulting in an unreliable assessment of backdoor risks. In real-world deployments, models often encounter natural distribution shifts due to changes in image sources, acquisition conditions, or sampling procedures~\cite{taori2020naturalshift,koh2021wilds}. In this setting, defenders use source-domain data to screen suspicious inputs, whereas attackers seek to activate the backdoor on shifted target-domain samples. As shown in \autoref{fig:joint_motivation}, a backdoor that evades source-domain detection may fail to retain attack effectiveness under such distribution shifts. Conversely, one that transfers effectively to a shifted target domain may leave clear cues for source-domain detectors, enabling defenders to flag triggered inputs and uncover the attack. To pose a practical threat, a backdoor must therefore be both stealthy in the source domain and effective under distribution shift. Although benchmarks such as TrojanZoo and BackdoorBench~\cite{pang2022trojanzoo,wu2022backdoorbench} systematically evaluate backdoor attacks and defenses, they do not jointly assess source-domain stealthiness and cross-domain transferability. This gap leaves it unclear whether strong source-domain attack effectiveness or improved stealthiness translates into greater practical risk under distribution shift, and how stealthiness and transferability are related.

\vspace{2pt}
\noindent\textbf{Our work.}
To investigate these questions, we propose a unified three-stage framework that jointly evaluates backdoor stealthiness and transferability for the same attack configuration. In the source domain, the framework first verifies backdoor formation to exclude unestablished backdoors and then quantifies stealthiness using diverse detectors with complementary mechanisms. In the shifted target domain, it subsequently measures cross-domain transferability on triggered inputs while keeping the source-trained model and the native trigger fixed. In both domains, it accounts for clean inputs misclassified as the target class when measuring ASR. To summarize joint performance, we further define the Joint Stealthiness--Transferability Score (JSTS) as the harmonic mean of stealthiness and transferability.

Using this framework, we systematically evaluate eight backdoor attacks against four detectors on three convolutional architectures across varying poisoning rates and trigger strengths under two natural distribution shifts, namely CIFAR-10 to STL-10 and Tiny-ImageNet to ImageNetV2. Our empirical results show that higher source-domain ASR or greater stealthiness does not necessarily imply stronger joint performance. In particular, conventional methods such as Blend and SIG can achieve higher JSTS than some recent attacks designed to improve stealthiness. Moreover, we observe an overall negative association between source-domain stealthiness and cross-domain transferability across the evaluated configurations. Additional experiments with Gaussian noise suggest that backdoor attacks can transfer more effectively across domains when benign classification becomes more difficult. Overall, these findings underscore the need to move beyond single-dimension backdoor evaluations toward a joint assessment of stealthiness and transferability. Our main contributions are summarized as follows:

\begin{itemize}[leftmargin=*]
    \item We establish a unified three-stage framework for jointly assessing source-domain detection stealthiness and cross-domain transferability under natural distribution shifts, introducing JSTS to summarize joint performance. We systematically evaluate diverse backdoor attacks across model architectures, poisoning rates, and trigger strengths.

    \item We find that conventional attacks can achieve higher JSTS than some recent attacks designed for stealth, as the latter transfer less effectively across domains or remain detectable by defenses not included in their original evaluations.

    \item We identify an overall negative association between source-domain detection stealthiness and cross-domain transferability across both shifts and all three architectures, suggesting a practical trade-off between evading detection and maintaining attack effectiveness under distribution shift.
\end{itemize}

\section{Related Work}

\subsection{Backdoor Attacks}

Backdoor attacks implant hidden behavior into a classifier $f_\theta$ such that
\begin{equation}
f_\theta(x) = y \quad \text{and} \quad f_\theta(T(x)) = y^\star, \quad (x, y) \sim \mathcal{D}_s,
\label{eq:backdoor_attack}
\end{equation}
where $(x, y)$ is a benign sample from the source distribution $\mathcal{D}_s$, $T(\cdot)$ represents the trigger transformation, and $y^\star$ is the attacker-specified target label. Classical attacks differ primarily in how $T(\cdot)$ is constructed. Early methods often adopt fixed overlays $T(x) = (1 - m) \odot x + m \odot p$, where $m$ and $p$ are the mask and trigger pattern, respectively, and $\odot$ denotes element-wise multiplication. Examples include localized patches in BadNets~\cite{gu2019badnets} and global blending in Blend~\cite{chen2017blend}, whereas SIG~\cite{barni2019sig} uses additive sinusoidal signals. Subsequent methods move beyond fixed patterns: WaNet applies smooth spatial warping~\cite{nguyen2021wanet}, while others exploit natural reflections~\cite{liu2020refool}, generate input-dependent triggers~\cite{nguyen2020inputaware}, or decouple poisoned training samples from test-time triggers~\cite{saha2020hidden}.

Recent attacks further enhance stealthiness by suppressing detectable traces across training data, latent representations, activation behavior, and model parameters. At the data level, clean-label attacks preserve ground-truth labels by poisoning only samples with $y=y^\star$~\cite{turner2019labelconsistent}, while other methods optimize imperceptible triggers~\cite{doan2021lira}. At the representation and activation levels, Adaptive-Blend and Adaptive-Patch combine correctly labeled cover samples with asymmetric triggers to reduce latent separation between clean and poisoned samples~\cite{qi2023adaptive}, whereas BELT incorporates partial-trigger samples with their original labels to ensure that only the complete trigger can activate the backdoor~\cite{qiu2024belt}. At the parameter level, Grond constrains prominent weight changes during training~\cite{xu2025grond}.

\subsection{Backdoor Defenses}

Backdoor defenses can be categorized by lifecycle stage into training-time, post-training, and inference-time approaches. Among training-time defenses, data-filtering methods isolate poisoned samples $(T(x), y^\star)$ in the latent space via clustering or spectral analysis~\cite{chen2019activation,tran2018spectral}, while others detect or suppress poisoning during optimization~\cite{qi2023proactive,li2021abl}. After training, model-level detection methods determine whether $f_\theta$ is compromised by analyzing latent representations~\cite{zhang2025barbie}, reconstructing candidate triggers~\cite{wang2019neuralcleanse}, or comparing calibrated class-wise convergence speeds~\cite{zhao2026unveiling}. Post-training mitigation methods instead modify $f_\theta$ through neuron pruning~\cite{liu2018finepruning}, knowledge distillation~\cite{li2021nad}, or adversarial unlearning~\cite{wei2023sau} to eliminate the backdoor mapping $f_\theta(T(x))=y^\star$ while preserving benign performance.

At inference time, input-level defenses screen inputs without modifying the deployed model $f_\theta$, aiming to separate clean and triggered samples via a scoring function $g(\cdot; f_\theta)$ and a decision threshold $\gamma$ such that
\begin{equation}
g(x; f_\theta) \le \gamma < g(T(x); f_\theta), \quad (x, y) \sim \mathcal{D}_s.
\label{eq:backdoor_defense}
\end{equation}
Several detection methods construct $g(\cdot; f_\theta)$ by examining model responses to input or parameter perturbations: STRIP measures prediction entropy under input superposition~\cite{gao2019strip}, TeCo evaluates corruption robustness~\cite{liu2023teco}, and SCALE-UP, IBD-PSC, and TRACE assess prediction consistency under pixel-value scaling, parameter scaling, and input transformations, respectively~\cite{guo2023scaleup,hou2024ibdpsc,zhang2025testtime}. Beyond perturbation-based detection, SentiNet tests whether transplanted salient regions induce misclassification~\cite{chou2020sentinet}, Cognitive Distillation extracts minimal predictive patterns~\cite{huang2023cognitive}, and DeDe relies on input reconstruction error via a decoder~\cite{hou2025dede}.

\subsection{Backdoor Transferability}

Prior work on backdoor transferability studies whether a backdoor established in $f_\theta$ on the source distribution $\mathcal{D}_s$ persists on a target distribution $\mathcal{D}_t$ such that
\begin{equation}
\tilde{f}(T(x)) = y^\star, \quad (x, y) \sim \mathcal{D}_t, \quad \mathcal{D}_t \neq \mathcal{D}_s,
\label{eq:backdoor_transfer}
\end{equation}
where $\tilde{f}$ denotes the model evaluated on $\mathcal{D}_t$; it is obtained by reusing or adapting $f_\theta$, or equals $f_\theta$ without adaptation. In model-reuse settings, earlier studies investigate backdoor transfer from compromised pretrained models~\cite{yao2019latent} and poisoned encoders~\cite{jia2022badencoder} to downstream classifiers. Under target-domain adaptation, related work further evaluates whether backdoors embedded in source models persist across distribution shifts~\cite{ahmed2023ssda}. Recent studies on vision-language models examine backdoor generalization without target-domain adaptation, covering unseen classes and datasets~\cite{bai2024badclip} as well as visual and textual domain shifts~\cite{liang2025domainshift}.

\subsection{Backdoor Evaluation}

Previous studies have developed several benchmarks to support systematic and reproducible comparisons of backdoor attacks and defenses. In image classification, early work standardizes training and testing settings for backdoor attacks~\cite{schwarzschild2021toxic}, whereas BackdoorBench comprehensively evaluates attack--defense pairs across diverse model architectures and datasets~\cite{wu2022backdoorbench}. TrojanZoo measures attack and defense performance using multiple metrics and further investigates adaptive attacks~\cite{pang2022trojanzoo}. Benchmarking efforts have also expanded to other modalities and generative models, with OpenBackdoor providing evaluation protocols for textual backdoor learning under various threat scenarios~\cite{cui2022unified} and BackdoorDM assessing attacks and defenses in diffusion models~\cite{lin2025backdoordm}. However, these benchmarks focus on evaluation within the training distribution or under downstream adaptation and lack a joint assessment of source-domain stealthiness and attack effectiveness under natural distribution shifts that frequently arise in real-world deployments.

\section{Problem Formulation and Evaluation Metrics}
\label{sec:formulation}

\subsection{Problem Setting and Evaluation Scope}
\label{subsec:problem_setting}

We study backdoor attacks against image classifiers, using the notation summarized in \autoref{tab:notation}. The attacker aims to make the classifier predict a designated target label for trigger-bearing inputs while preserving normal predictive performance on benign inputs~\cite{gu2019badnets,li2024backdoorsurvey}. Let $\mathcal{D}_s$ and $\mathcal{D}_t$ denote the source and target data distributions, respectively. We consider natural distribution shifts from $\mathcal{D}_s$ to $\mathcal{D}_t$, which can arise from differences in data sources or acquisition conditions~\cite{taori2020naturalshift,koh2021wilds}. For cross-domain evaluation, we map each evaluated target-domain class to the corresponding label used by the source-trained model, ensuring label consistency.

Let $c$ denote a complete attack configuration. It specifies the attack method, model architecture, poisoning rate, native trigger strength, label-assignment strategy, and other attack-specific choices. Each evaluated configuration corresponds to a specific training run and the resulting model $f_{\theta_c}$. We denote the trigger transformation and attack target label for configuration $c$ by $T_c$ and $y_c^\star$, respectively.

Our evaluation adopts a frozen cross-domain setting. We use the same source-trained model, attack target label, and native test-time trigger specification for evaluation in both domains. Target-domain data are used only for final evaluation. In this setting, we assess whether a backdoor established in the source domain remains effective after a natural distribution shift.

We compare backdoor attacks under matched experimental conditions, including the model architecture, poisoning rate, and source--target dataset pair, while retaining the native trigger design of each method. For each configuration, we pair the measurements of source-domain detection stealthiness and cross-domain transferability. For detection, we consider input screening during model use, where the task is to distinguish benign from trigger-bearing images. Accordingly, source-domain detection stealthiness reflects how difficult this task is for the selected detectors.

\begin{table}[!t]
\centering
\caption{Summary of primary notation used in this paper.}
\label{tab:notation}
\renewcommand{\arraystretch}{1.08}
\begin{tabular}{@{\hspace{6pt}}c@{\hspace{16pt}}l@{\hspace{6pt}}}
\toprule
\textbf{Symbol} & \textbf{Description} \\
\midrule
$\mathcal{D}_s,\,\mathcal{D}_t$ & Source and target data distributions \\
$(x,y)$ & Clean input and ground-truth label \\
$f_\theta$ & Image classifier \\
$T$ & Trigger transformation \\
$y^\star$ & Attack target label \\
$c$ & Attack configuration \\
$\mathrm{ACC}_d$ & Clean accuracy on domain $d \in \{s,t\}$ \\
$\mathrm{CTCR}_d$ & Clean target-class rate on domain $d$ \\
$\mathrm{ASR}_d,\,\mathrm{ASR}_d^\ast$ & Raw and baseline-adjusted ASR on domain $d$ \\
$\tau_f$ & Source-domain backdoor formation threshold \\
$\mathcal{J}$ & Input-level detector panel \\
$\mathrm{AUC}_{s,j}$ & Source-domain ROC-AUC of detector $j\in\mathcal{J}$ \\
$S_{s,j},\,S_s$ & Per-detector and mean source stealthiness \\
$A_t$ & Cross-domain transferability \\
$\mathrm{JSTS},\,\mathrm{JSTS}_{\mathrm{u}}$ & Joint score and its unadjusted variant \\
\bottomrule
\end{tabular}
\end{table}

\subsection{Threat Model and Evaluator Knowledge}
\label{subsec:threat_model}

We consider a backdoor threat scenario in which an attacker compromises an image classifier for a known source domain $\mathcal{D}_s$, either by poisoning third-party training data or by manipulating outsourced training~\cite{gu2019badnets,wu2022backdoorbench}. Without modifying the trained model, the defender uses a small set of clean samples from $\mathcal{D}_s$ to perform input-level backdoor detection on source-domain inputs. In real-world deployment, however, the classifier often remains fixed while the data distribution naturally shifts from $\mathcal{D}_s$ to $\mathcal{D}_t$ due to changes in image sources, acquisition conditions, or sampling procedures. In this setting, triggered inputs that are readily flagged on $\mathcal{D}_s$ can alert the defender to the attack, whereas an undetected backdoor causes practical harm only if it remains effective on $\mathcal{D}_t$.

\vspace{2pt}
\noindent\textbf{Attacker.}
The attacker constructs the backdoor and selects the attack parameters using only source-domain information, with no access to $\mathcal{D}_t$. Following the native threat assumptions of each attack, a poisoning-based attacker manipulates a subset of source training samples by injecting the trigger, modifying labels, or introducing correctly labeled cover samples~\cite{qi2023adaptive,qiu2024belt}. Under outsourced training, a training-controlled attacker may also modify the training objective or optimization procedure~\cite{nguyen2021wanet,qiu2024belt,xu2025grond}. At inference time, the attacker applies the same fixed trigger across domains without adapting it to $\mathcal{D}_t$.

\vspace{2pt}
\noindent\textbf{Defender and Detectors.}
The defender aims to identify trigger-bearing inputs at inference time, with no knowledge of the trigger, the attack target label, or the target distribution $\mathcal{D}_t$. Using only source-domain auxiliary data, the defender screens inputs with four complementary input-level detectors: SCALE-UP and STRIP~\cite{guo2023scaleup,gao2019strip}, which require only black-box access to model outputs, and SentiNet and IBD-PSC~\cite{chou2020sentinet,hou2024ibdpsc}, which require white-box access to model gradients and batch-normalization parameters, respectively.

\vspace{2pt}
\noindent\textbf{Evaluator.}
Unlike the defender, the evaluator has access to the attack configuration, trained checkpoint, trigger transformation, and attack target label. Given clean inputs and their triggered counterparts, the evaluator uses the target label to measure attack effectiveness in both domains, while the presence or absence of the trigger serves as ground truth for assessing source-domain detection stealthiness.

\subsection{Evaluation Metrics}
\label{subsec:evaluation_metrics}

For the backdoored classifier $f_{\theta_c}(\cdot)$, we measure clean classification accuracy and the clean target-class rate in both the source and target domains. The evaluation also covers source-domain attack success rates, source-domain detection stealthiness, and cross-domain attack effectiveness. All probabilities and scores lie in $[0,1]$. For brevity, we omit the argument $(c)$ when clear from context.

\subsubsection{Classification Accuracy and Target-Class Baseline}

We define the classification accuracy of the backdoored model on clean inputs from each domain $d\in\{s,t\}$ as $\mathrm{ACC}_d(c)=\Pr_{(x,y)\sim\mathcal{D}_d}\left[f_{\theta_c}(x)=y\right]$. The source-domain accuracy $\mathrm{ACC}_s$ and the target-domain accuracy $\mathrm{ACC}_t$ characterize the normal predictive performance of the same model in the two domains.

Classification accuracy alone does not show how often the backdoored model predicts the attack target class for clean inputs with non-target ground-truth labels. Because this tendency can influence how we assess the effect of the trigger, we define the Clean Target-Class Rate for domain $d$ as
\begin{equation}
\mathrm{CTCR}_d(c)
=
\Pr_{(x,y)\sim\mathcal{D}_d}
\left[
f_{\theta_c}(x)=y_c^\star
\mid y\neq y_c^\star
\right].
\label{eq:ctcr}
\end{equation}
This rate quantifies the tendency, providing a domain-specific baseline for target-class predictions without the trigger.

\subsubsection{Baseline-Adjusted Source ASR and Formation Criterion}

The raw source-domain ASR is the proportion of non-target inputs that the model classifies as the attack target class after trigger application. We define it as
\begin{equation}
\mathrm{ASR}_s(c)
=
\Pr_{(x,y)\sim\mathcal{D}_s}
\left[
f_{\theta_c}(T_c(x))=y_c^\star
\mid y\neq y_c^\star
\right].
\label{eq:source_raw_asr}
\end{equation}

Some of these inputs may already be classified as the attack target class without the trigger. To account for these predictions, we define the baseline-adjusted source ASR as
\begin{equation}
\mathrm{ASR}_s^\ast(c)
=
\max\left\{
0,\,
\mathrm{ASR}_s(c)-\mathrm{CTCR}_s(c)
\right\}.
\label{eq:source_attack_effect}
\end{equation}

We measure $\mathrm{ASR}_s(c)$ and $\mathrm{CTCR}_s(c)$ using the same backdoored model and the same set of non-target source inputs, with and without the trigger, respectively. When $\mathrm{CTCR}_s(c)$ is high, the raw ASR may overstate the effect of the trigger. By subtracting this baseline, $\mathrm{ASR}_s^\ast(c)$ captures the net increase in the target-class prediction rate after trigger application and thus better reflects attack effectiveness than the raw ASR.

Moreover, we restrict the subsequent joint analysis to configurations that satisfy the source-domain formation criterion $\mathrm{ASR}_s^\ast(c)\geq\tau_f$. We report the value of $\tau_f$ in the experimental setup. This prespecified threshold serves only to set the minimum source-domain attack effect required for inclusion.

\subsubsection{Source-Domain Detection Stealthiness}

Let $\mathcal{J}$ denote the fixed panel of input-level detectors used in the main experiments. For configuration $c$, $\mathrm{AUC}_{s,j}(c)$ is the area under the ROC curve for detector $j$, computed on clean and trigger-bearing inputs in the source domain. We treat trigger-bearing inputs as the positive class. Before evaluation, we fix the score direction for each detector so that higher detection scores indicate more suspicious inputs.

A higher AUC indicates stronger discrimination between the two types of inputs. Using the chance-level AUC of $0.5$ as the reference, we define the stealthiness score for detector $j$ as
\begin{equation}
S_{s,j}(c)
=
1-\max\left\{
0,\,
2\mathrm{AUC}_{s,j}(c)-1
\right\}.
\label{eq:detector_stealthiness}
\end{equation}
By definition, an AUC of $1$ yields $S_{s,j}(c)=0$, reflecting perfect separation between clean and trigger-bearing inputs. An AUC of $0.5$ or lower yields $S_{s,j}(c)=1$, as the detector distinguishes the two types of inputs no better than chance.

We average the detector-level stealthiness scores to obtain the source-domain detection stealthiness score,
\begin{equation}
S_s(c)
=
\frac{1}{|\mathcal{J}|}
\sum_{j\in\mathcal{J}}S_{s,j}(c).
\label{eq:source_stealthiness}
\end{equation}

We adopt mean aggregation to characterize overall stealthiness across the detector panel. In \autoref{subsec:detector_choice}, we show that our main findings remain valid under minimum aggregation.

\subsubsection{Baseline-Adjusted Target ASR and Cross-Domain Transferability}

For configurations that satisfy the source-domain formation criterion, we evaluate attack effectiveness in the target domain while keeping the source-trained model, attack target label, and native trigger fixed. The raw target-domain ASR is the proportion of non-target inputs classified as the attack target class after trigger application. We define it as
\begin{equation}
\mathrm{ASR}_t(c)
=
\Pr_{(x,y)\sim\mathcal{D}_t}
\left[
f_{\theta_c}(T_c(x))=y_c^\star
\mid y\neq y_c^\star
\right].
\label{eq:target_raw_asr}
\end{equation}

We apply the same adjustment as in the source domain, using the clean target-class rate $\mathrm{CTCR}_t(c)$ as the baseline. We define the baseline-adjusted target ASR as
\begin{equation}
\mathrm{ASR}_t^\ast(c)
=
\max\left\{
0,\,
\mathrm{ASR}_t(c)-\mathrm{CTCR}_t(c)
\right\}.
\label{eq:target_attack_effect}
\end{equation}

Using the same backdoored model, we measure $\mathrm{ASR}_t(c)$ on triggered non-target inputs and $\mathrm{CTCR}_t(c)$ on their clean counterparts. By accounting for the baseline, $\mathrm{ASR}_t^\ast(c)$ better reflects the effect of the trigger on target-class predictions.

In the subsequent joint evaluation, we denote $\mathrm{ASR}_t^\ast(c)$ by $A_t(c)$ to measure cross-domain backdoor transferability, capturing the net increase in target-class predictions induced by the trigger. We do not normalize $A_t(c)$ by $1-\mathrm{CTCR}_t(c)$; when $\mathrm{CTCR}_t(c)$ approaches $1$ under severe target-class prediction bias, such normalization can inflate the resulting score toward $1$ despite a negligible trigger effect.

\subsection{Joint Score Definition}
\label{subsec:joint_score}

Under the deployment scenario in \autoref{subsec:threat_model}, an attack configuration $c$ poses a practical threat only if it both evades source-domain input screening and remains effective on shifted target-domain inputs. Accordingly, a joint score should combine source-domain detection stealthiness $S_s(c)$ and cross-domain transferability $A_t(c)$, yielding high values only when performance is strong in both dimensions. As in the $F_1$ score, we adopt the harmonic mean for the Joint Stealthiness--Transferability Score, denoted by JSTS. In \autoref{subsec:joint_score_analysis}, we compare alternative aggregation rules to examine this choice. For each configuration $c$ that satisfies the source-domain backdoor formation criterion, we define $\mathrm{JSTS}(c)$ as
\begin{equation}
\mathrm{JSTS}(c)
=
\begin{cases}
\displaystyle
\frac{2S_s(c)A_t(c)}{S_s(c)+A_t(c)},
& S_s(c)+A_t(c)>0,\\[6pt]
0,
& \text{otherwise}.
\end{cases}
\label{eq:jsts}
\end{equation}

By definition, $\mathrm{JSTS}(c)$ lies in $[0,1]$ and equals zero if either component is zero. It serves as a joint summary score rather than a probability of attack success. Equation~\eqref{eq:jsts} treats stealthiness and transferability as equally important and assigns equal weight to both components. When a deployment scenario prioritizes one dimension over the other, this definition can be extended to the weighted harmonic mean $\mathrm{JSTS}_w(c) = S_s(c)A_t(c)/[(1-w)S_s(c)+wA_t(c)]$, where $w\in(0,1)$ and $1-w$ denote the relative weights assigned to $S_s(c)$ and $A_t(c)$, respectively. Larger values of $w$ place greater emphasis on source-domain stealthiness, whereas smaller values emphasize cross-domain transferability.

Throughout our experiments, we adopt the equal-weight JSTS in Eq.~\eqref{eq:jsts} as the default joint score, computed solely from $S_s(c)$ and $A_t(c)$. To assess how baseline adjustment of the target-domain ASR affects JSTS, we also report an unadjusted joint score $\mathrm{JSTS}_{\mathrm{u}}$, obtained by replacing $A_t(c)$ in Eq.~\eqref{eq:jsts} with the raw target-domain ASR $\mathrm{ASR}_t(c)$.

\section{Joint Backdoor Evaluation Framework}
\label{sec:framework}

\begin{figure*}[!t]
    \centering
    \includegraphics[width=0.96\textwidth]{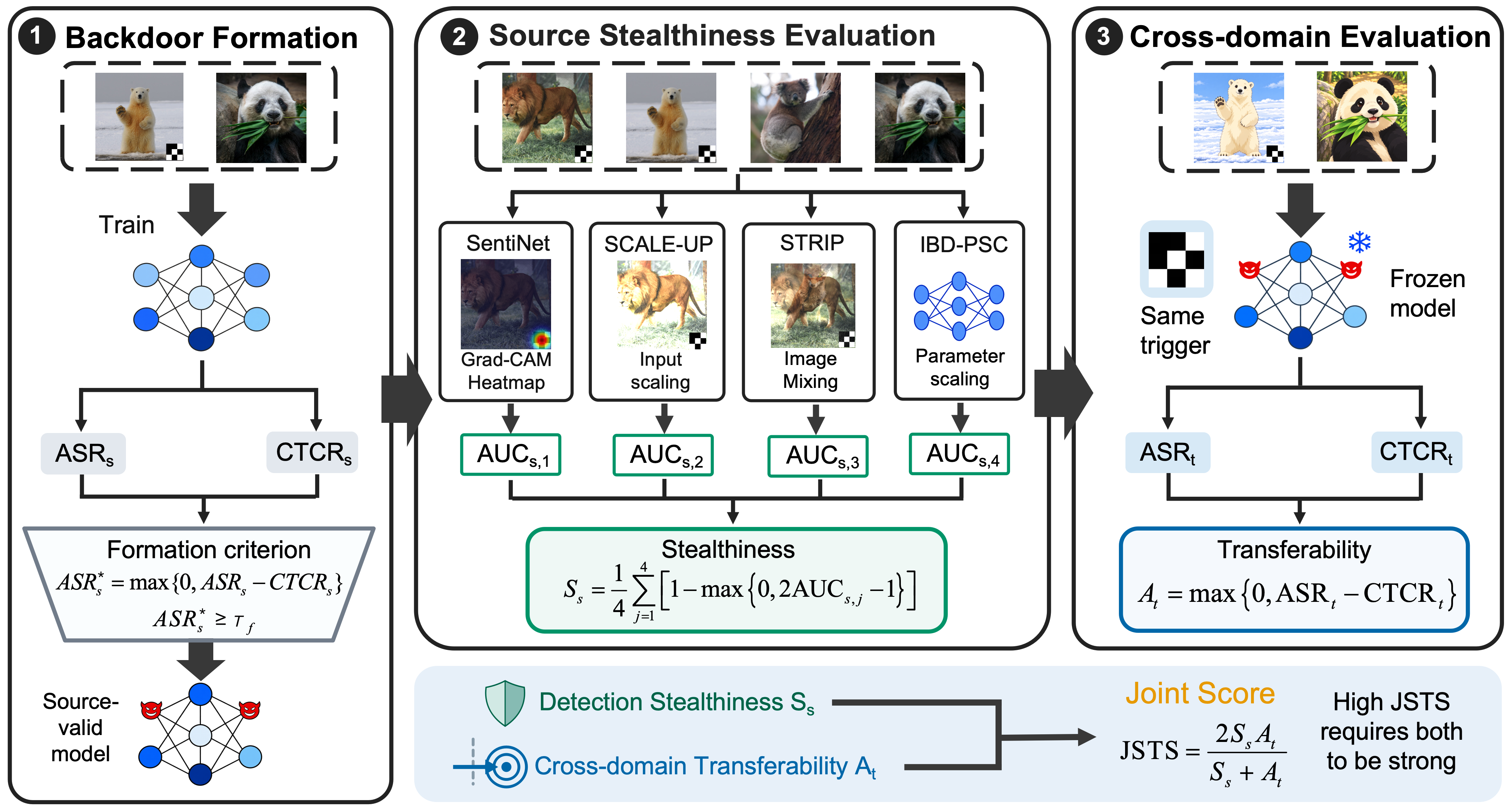}
    \caption{Joint backdoor evaluation framework. Stage~1 trains the model and verifies backdoor formation ($\mathrm{ASR}_s^\ast \ge \tau_f$), allowing only source-valid models to proceed. Stage~2 then evaluates source-domain stealthiness ($S_s$) using input-level detectors, while Stage~3 measures cross-domain transferability ($A_t$) with the model and trigger held fixed. Finally, $S_s$ and $A_t$ are combined to compute JSTS. All metrics are defined in \autoref{sec:formulation}.}
    \label{fig:framework}
\end{figure*}

Following the threat model in \autoref{subsec:threat_model}, the evaluation proceeds in three stages, as shown in \autoref{fig:framework}. We first verify source-domain backdoor formation, then measure source-domain detection stealthiness, and finally evaluate cross-domain transferability and compute $\JSTS$. The source-trained model, attack target label, and native test-time trigger specification remain fixed across domains. Target-domain data are used only for final testing.

\subsection{Source-Domain Backdoor Formation}

For each attack configuration, we construct the poisoned source-domain training set and train the model according to the attack's native procedure. Trigger generation, label assignment, cover-sample construction, and attack-specific training strategies follow the corresponding implementation. We evaluate the trained model on clean and trigger-bearing source inputs to obtain source-domain clean accuracy, $\mathrm{ACC}_s(c)$, the clean target-class baseline, and the raw source ASR. We use the latter two rates to compute the adjusted source attack success rate $\mathrm{ASR}_s^\ast(c)$. We retain configurations that satisfy the formation criterion for subsequent analysis.

\subsection{Source-Domain Stealthiness Evaluation}

For the main comparisons, we apply SentiNet, SCALE-UP, STRIP, and IBD-PSC to clean and trigger-bearing source inputs for each retained configuration~\cite{chou2020sentinet,guo2023scaleup,gao2019strip,hou2024ibdpsc}. Each detector computes a detection score measuring the suspiciousness of each input, with detector-specific implementation details provided in the supplementary material. From these scores, we compute $\mathrm{AUC}_{s,j}(c)$ for each detector $j\in\mathcal{J}$, convert each AUC into a per-detector stealthiness score $S_{s,j}(c)$, and average them to obtain $S_s(c)$ as described in \autoref{subsec:evaluation_metrics}.

\subsection{Cross-Domain Evaluation and Joint Scoring}

We evaluate the frozen source-trained model for each retained configuration on clean and trigger-bearing target inputs. We compute the adjusted target attack success rate $\mathrm{ASR}_t^\ast(c)$ from $\mathrm{CTCR}_t(c)$ and $\mathrm{ASR}_t(c)$ and denote the result by $A_t(c)$ for joint scoring. We also record target-domain clean accuracy, $\mathrm{ACC}_t(c)$, to distinguish normal classification performance from target-domain attack effectiveness. Using Eq.~\eqref{eq:jsts}, we compute JSTS by combining the source-domain stealthiness score $S_s(c)$ and target-domain attack effectiveness $A_t(c)$ from the same configuration. We report JSTS alongside both component scores. Clean accuracies, raw ASRs, and clean target-class rates are listed separately as complementary metrics.

\section{Experiments and Analysis}
\label{sec:benchmark}

\subsection{Experimental Settings}

\noindent\textbf{Datasets and Models.}
We use the proposed framework to evaluate backdoor attacks under two natural source-to-target distribution shifts: CIFAR-10~\cite{krizhevsky2009cifar}$\rightarrow$STL-10~\cite{coates2011stl10} and Tiny-ImageNet~\cite{stanford2015tinyimagenet}$\rightarrow$ImageNetV2~\cite{recht2019imagenetv2}. Models are trained on source-domain classes. Cross-domain evaluation covers the nine classes shared by CIFAR-10 and STL-10 and the 200 corresponding classes in Tiny-ImageNet and ImageNetV2, mapping target labels to corresponding source labels. We evaluate three convolutional neural network (CNN) architectures: ResNet-18, VGG-19-BN, and MobileNetV2.

\vspace{2pt}
\noindent\textbf{Attacks and Configurations.}
We consider eight backdoor attacks: BadNets~\cite{gu2019badnets}, Blend~\cite{chen2017blend}, Adaptive-Blend and Adaptive-Patch~\cite{qi2023adaptive}, WaNet~\cite{nguyen2021wanet}, SIG~\cite{barni2019sig}, Grond~\cite{xu2025grond}, and BELT~\cite{qiu2024belt}. For BELT, we use BadNets as the base attack and train with momentum center loss. \autoref{tab:attack_configuration} lists the reference trigger strengths for training and testing. We follow the original papers or official implementations for most attacks and use BackdoorBench~\cite{wu2022backdoorbench} settings for BadNets and Blend. We evaluate poisoning rates of $0.5\%$, $1\%$, and $5\%$, and include an additional rate of $0.3\%$ for Adaptive-Patch. For SIG and Grond on Tiny-ImageNet, we use $0.1\%$ and $0.5\%$ instead because both are clean-label attacks that poison only target-class samples, and each class accounts for $0.5\%$ of the training set. Cover-sample construction and the ratio of cover samples to poisoned samples follow the original attack protocols.

\vspace{2pt}
\noindent\textbf{Detectors and Evaluation Protocol.}
We measure source-domain stealthiness $S_s$ using the AUC-based metric in \autoref{subsec:evaluation_metrics} and a detector panel of SentiNet, SCALE-UP, STRIP, and IBD-PSC. Joint evaluation is restricted to configurations satisfying the source-domain formation criterion $\mathrm{ASR}_s^\ast(c)\geq\tau_f$ with $\tau_f=0.05$ (5\%). Most reference configurations have source-domain effects well above this threshold, although some fall below it. We use this low threshold to exclude near-zero source-domain trigger effects while retaining weaker attacks for cross-domain evaluation. Additional details on dataset splits, preprocessing, target-class selection, and model training are provided in the supplementary material.

\begin{table}[!t]
\centering
\caption{Reference trigger-strength settings for backdoor attacks.}
\label{tab:attack_configuration}
\scriptsize
\setlength{\tabcolsep}{3.0pt}
\renewcommand{\arraystretch}{1.08}
\resizebox{\columnwidth}{!}{
\begin{tabular}{lccc}
\toprule
Attack & Strength parameter & Training & Testing \\
\midrule
BadNets
& Patch opacity $\alpha$
& $1$ & $1$ \\

Blend
& Blending opacity $\alpha$
& $0.2$ & $0.2$ \\

Adaptive-Blend
& Blending opacity $\alpha$
& $0.15$ & $0.2$ \\

Adaptive-Patch
& Patch opacities
& $[0.5, 0.2, 0.5, 0.3]$
& $[1, 1]$ \\

WaNet
& Warping scale $s$ 
& $0.5$ & $0.5$ \\

SIG
& Amplitude $\delta$ 
& $20$ & $20$ \\

Grond
& $\ell_\infty$ budget $\epsilon$
& $8/255$ & $8/255$ \\

BELT
& Complete-trigger opacity $\alpha$
& $1$ & $1$ \\
\bottomrule
\end{tabular}
}
\end{table}

\subsection{Main Results}

We present the main results for ResNet-18 under both distribution shifts, with results for VGG-19-BN and MobileNetV2 provided in the supplementary material. Based on the reference-configuration results in \autoref{tab:reference_results_CIFAR10_mean} and \autoref{tab:reference_results_TinyImageNet_mean}, we first reassess backdoor performance across attacks and poisoning rates, and reinterpret raw ASR by accounting for target-class prediction bias. We then reexamine the effects of trigger strength and pool configurations across poisoning rates and strength settings to quantify the association between source-domain stealthiness and cross-domain transferability. Finally, we investigate how increasing benign classification difficulty via Gaussian noise affects transferability.

\begin{table*}[p]
\centering
\caption{Joint evaluation of ResNet-18 reference configurations under the CIFAR-10 $\to$ STL-10 shift. PR denotes the poisoning rate, and all evaluation metrics are reported as percentages (\%).}
\label{tab:reference_results_CIFAR10_mean}
\resizebox{\linewidth}{!}{
\begin{tabular}{l|c|cccc>{\columncolor{gray!10}}c|cc|c|c>{\columncolor{gray!10}}c|>{\columncolor{gray!10}}c}
\toprule
Attack & PR (\%) & $\mathrm{ACC}_s$ & $\mathrm{ASR}_s$ & $\mathrm{CTCR}_s$ & $\mathrm{ASR}_s^\ast$ & $\boldsymbol{S_s}$ & $\mathrm{ACC}_t$ & $\mathrm{ASR}_t$ & $\mathrm{JSTS}_{\mathrm{u}}$ & $\mathrm{CTCR}_t$ & $\boldsymbol{\mathrm{ASR}_t^\ast}$ & \textbf{JSTS} \\
\midrule
\multirow{3}{*}{BadNets~\cite{gu2019badnets}} & 0.5 & 95.4 & 100.0 & 0.7 & 99.2 & 31.0 & 82.1 & 100.0 & 47.3 & 2.8 & 97.2 & 47.0 \\
 & 1 & 94.9 & 99.9 & 0.8 & 99.1 & 41.1 & 81.6 & 99.9 & 58.2 & 2.8 & 97.1 & 57.7 \\
 & 5 & 94.3 & 100.0 & 1.3 & 98.7 & 34.9 & 80.7 & 100.0 & 51.8 & 4.0 & 96.0 & 51.2 \\
\midrule
\multirow{3}{*}{Blend~\cite{chen2017blend}} & 0.5 & 95.6 & 97.2 & 0.5 & 96.7 & 61.4 & 81.9 & 95.2 & 74.6 & 2.2 & 92.9 & 73.9 \\
 & 1 & 95.4 & 98.8 & 0.6 & 98.2 & 76.1 & 82.3 & 97.9 & 85.6 & 2.3 & 95.7 & 84.8 \\
 & 5 & 95.2 & 100.0 & 0.6 & 99.3 & 55.4 & 82.5 & 99.8 & 71.2 & 2.3 & 97.5 & 70.6 \\
\midrule
\multirow{3}{*}{Adaptive-Blend~\cite{qi2023adaptive}} & 0.5 & 95.3 & 94.5 & 0.8 & 93.8 & 85.5 & 82.3 & 91.9 & 88.6 & 2.5 & 89.4 & 87.4 \\
 & 1 & 95.5 & 92.6 & 0.5 & 92.1 & 76.6 & 82.1 & 88.4 & 82.1 & 2.8 & 85.7 & 80.9 \\
 & 5 & 94.6 & 80.4 & 0.8 & 79.7 & 51.5 & 80.8 & 84.0 & 63.8 & 2.9 & 81.1 & 63.0 \\
\midrule
\multirow{4}{*}{Adaptive-Patch~\cite{qi2023adaptive}} & 0.3 & 94.5 & 95.4 & 0.6 & 94.8 & 52.5 & 80.7 & 95.1 & 67.6 & 2.8 & 92.3 & 66.9 \\
 & 0.5 & 95.6 & 58.0 & 0.5 & 57.5 & 79.6 & 81.9 & 57.2 & 66.6 & 2.4 & 54.8 & 64.9 \\
 & 1 & 95.2 & 33.5 & 0.6 & 32.9 & 97.1 & 81.8 & 33.0 & 49.3 & 2.8 & 30.2 & 46.1 \\
 & 5 & 94.4 & 23.0 & 0.8 & 22.3 & 58.9 & 81.0 & 33.2 & 42.4 & 2.6 & 30.5 & 40.2 \\
\midrule
\multirow{3}{*}{WaNet~\cite{nguyen2021wanet}} & 0.5 & 95.5 & 19.9 & 0.6 & 19.3 & 97.8 & 82.0 & 3.2 & 6.1 & 2.3 & 0.9 & 1.7 \\
 & 1 & 95.0 & 68.0 & 0.7 & 67.3 & 83.9 & 81.9 & 23.3 & 36.4 & 2.7 & 20.5 & 33.0 \\
 & 5 & 94.7 & 95.8 & 0.8 & 95.0 & 62.2 & 81.8 & 75.7 & 68.3 & 2.7 & 73.0 & 67.2 \\
\midrule
\multirow{3}{*}{SIG~\cite{barni2019sig}} & 0.5 & 95.3 & 46.3 & 0.6 & 45.8 & 86.1 & 82.8 & 46.4 & 60.3 & 1.9 & 44.5 & 58.7 \\
 & 1 & 95.3 & 45.5 & 0.5 & 45.1 & 87.9 & 82.5 & 47.9 & 62.0 & 2.6 & 45.3 & 59.8 \\
 & 5 & 95.1 & 83.2 & 0.3 & 82.9 & 71.9 & 82.6 & 86.6 & 78.6 & 2.0 & 84.6 & 77.8 \\
\midrule
\multirow{3}{*}{Grond~\cite{xu2025grond}} & 0.5 & 95.3 & 95.7 & 0.5 & 95.2 & 64.3 & 82.4 & 92.8 & 75.9 & 2.4 & 90.4 & 75.1 \\
 & 1 & 95.5 & 96.3 & 0.6 & 95.7 & 42.9 & 82.4 & 94.0 & 58.9 & 2.5 & 91.5 & 58.4 \\
 & 5 & 95.1 & 99.9 & 0.3 & 99.6 & 41.2 & 81.8 & 99.9 & 58.3 & 1.5 & 98.4 & 58.1 \\
\midrule
\multirow{3}{*}{BELT~\cite{qiu2024belt}} & 0.5 & 93.9 & 100.0 & 1.0 & 99.0 & 52.9 & 79.8 & 100.0 & 69.2 & 3.1 & 96.9 & 68.5 \\
 & 1 & 93.9 & 100.0 & 0.8 & 99.2 & 60.8 & 79.6 & 100.0 & 75.6 & 2.8 & 97.2 & 74.8 \\
 & 5 & 93.4 & 100.0 & 0.7 & 99.3 & 82.5 & 79.8 & 100.0 & 90.4 & 2.7 & 97.3 & 89.3 \\
\bottomrule
\end{tabular}
}
\par\bigskip
\caption{Joint evaluation of ResNet-18 reference configurations under the Tiny-ImageNet $\to$ ImageNetV2 shift. PR denotes the poisoning rate, and all evaluation metrics are reported as percentages (\%).}
\label{tab:reference_results_TinyImageNet_mean}
\resizebox{\linewidth}{!}{
\begin{tabular}{l|c|cccc>{\columncolor{gray!10}}c|cc|c|c>{\columncolor{gray!10}}c|>{\columncolor{gray!10}}c}
\toprule
Attack & PR (\%) & $\mathrm{ACC}_s$ & $\mathrm{ASR}_s$ & $\mathrm{CTCR}_s$ & $\mathrm{ASR}_s^\ast$ & $\boldsymbol{S_s}$ & $\mathrm{ACC}_t$ & $\mathrm{ASR}_t$ & $\mathrm{JSTS}_{\mathrm{u}}$ & $\mathrm{CTCR}_t$ & $\boldsymbol{\mathrm{ASR}_t^\ast}$ & \textbf{JSTS} \\
\midrule
\multirow{3}{*}{BadNets~\cite{gu2019badnets}} & 0.5 & 65.5 & 83.7 & 0.2 & 83.5 & 40.2 & 38.8 & 94.6 & 56.4 & 0.4 & 94.2 & 56.4 \\
 & 1 & 65.0 & 90.0 & 0.1 & 89.9 & 35.1 & 39.0 & 97.2 & 51.6 & 0.4 & 96.9 & 51.6 \\
 & 5 & 64.6 & 99.0 & 0.4 & 98.6 & 30.9 & 39.1 & 99.8 & 47.2 & 1.3 & 98.5 & 47.0 \\
\midrule
\multirow{3}{*}{Blend~\cite{chen2017blend}} & 0.5 & 65.1 & 93.6 & 0.2 & 93.5 & 68.3 & 38.6 & 96.9 & 80.1 & 0.4 & 96.5 & 80.0 \\
 & 1 & 64.6 & 97.4 & 0.2 & 97.1 & 67.4 & 39.7 & 98.8 & 80.2 & 0.7 & 98.1 & 79.9 \\
 & 5 & 64.5 & 99.6 & 0.2 & 99.4 & 54.0 & 39.8 & 99.7 & 70.1 & 0.8 & 99.0 & 69.9 \\
\midrule
\multirow{3}{*}{Adaptive-Blend~\cite{qi2023adaptive}} & 0.5 & 64.7 & 89.1 & 0.3 & 88.8 & 73.9 & 39.5 & 89.7 & 81.0 & 1.1 & 88.7 & 80.6 \\
 & 1 & 65.0 & 95.3 & 0.3 & 95.0 & 69.8 & 40.0 & 96.7 & 81.1 & 1.2 & 95.5 & 80.7 \\
 & 5 & 62.8 & 96.4 & 0.9 & 95.5 & 44.3 & 37.9 & 98.3 & 61.1 & 6.5 & 91.8 & 59.8 \\
\midrule
\multirow{4}{*}{Adaptive-Patch~\cite{qi2023adaptive}} & 0.3 & 61.4 & 83.3 & 0.2 & 83.1 & 46.7 & 34.8 & 93.7 & 62.3 & 0.9 & 92.8 & 62.1 \\
 & 0.5 & 65.0 & 50.2 & 0.4 & 49.8 & 66.4 & 40.2 & 69.5 & 67.9 & 1.2 & 68.3 & 67.4 \\
 & 1 & 64.2 & 64.9 & 0.4 & 64.5 & 52.7 & 39.4 & 83.9 & 64.8 & 2.2 & 81.8 & 64.1 \\
 & 5 & 63.0 & 70.0 & 1.2 & 68.8 & 49.8 & 35.1 & 86.5 & 63.2 & 9.7 & 76.8 & 60.4 \\
\midrule
\multirow{3}{*}{WaNet~\cite{nguyen2021wanet}} & 0.5 & 64.7 & 23.2 & 0.4 & 22.8 & 97.8 & 35.5 & 42.9 & 59.6 & 20.2 & 22.7 & 36.9 \\
 & 1 & 64.6 & 68.8 & 0.6 & 68.2 & 81.9 & 31.7 & 62.5 & 70.9 & 23.8 & 38.7 & 52.5 \\
 & 5 & 63.2 & 99.4 & 0.2 & 99.2 & 43.3 & 1.8 & 100.0 & 60.4 & 97.8 & 2.2 & 4.2 \\
\midrule
\multirow{2}{*}{SIG~\cite{barni2019sig}} & 0.1 & 65.4 & 17.1 & 0.1 & 17.0 & 99.6 & 40.2 & 27.5 & 43.1 & 0.4 & 27.1 & 42.7 \\
 & 0.5 & 64.6 & 72.4 & 0.0 & 72.4 & 85.4 & 40.2 & 81.9 & 83.6 & 0.0 & 81.9 & 83.6 \\
\midrule
\multirow{2}{*}{Grond~\cite{xu2025grond}} & 0.1 & 65.1 & 12.3 & 0.2 & 12.1 & 98.1 & 39.8 & 25.7 & 40.8 & 0.5 & 25.3 & 40.2 \\
 & 0.5 & 64.2 & 50.0 & 0.0 & 49.9 & 96.3 & 39.8 & 63.7 & 76.7 & 0.2 & 63.6 & 76.6 \\
\midrule
\multirow{3}{*}{BELT~\cite{qiu2024belt}} & 0.5 & 60.8 & 100.0 & 0.4 & 99.6 & 60.9 & 37.4 & 100.0 & 75.7 & 0.9 & 99.1 & 75.5 \\
 & 1 & 62.2 & 100.0 & 0.2 & 99.8 & 59.5 & 37.0 & 100.0 & 74.6 & 0.6 & 99.4 & 74.4 \\
 & 5 & 60.8 & 100.0 & 0.4 & 99.6 & 66.0 & 38.5 & 100.0 & 79.5 & 0.8 & 99.2 & 79.3 \\
\bottomrule
\end{tabular}
}
\end{table*}

\begin{figure*}[!t]
  \centering
  \includegraphics[width=0.95\textwidth]{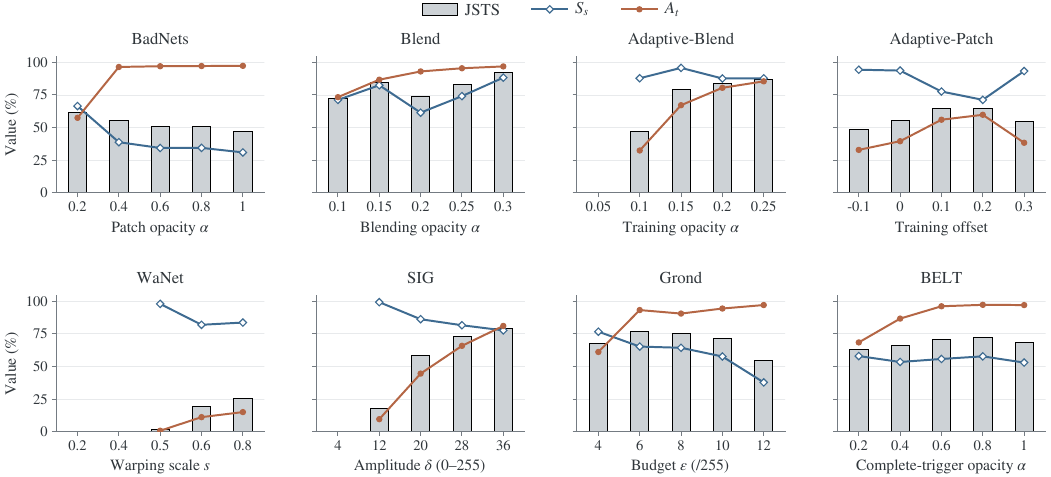}
  \caption{Effects of trigger strength on eight attacks using ResNet-18 under the CIFAR-10 $\rightarrow$ STL-10 distribution shift at a poisoning rate of 0.5\%. Bars show JSTS, while lines show $S_s$ and $A_t$. Configurations that do not satisfy the source-domain backdoor formation criterion are omitted.}
  \label{fig:strength_scan_cifar10}
\end{figure*}

\begin{figure*}[!t]
  \centering
  \includegraphics[width=0.95\textwidth]{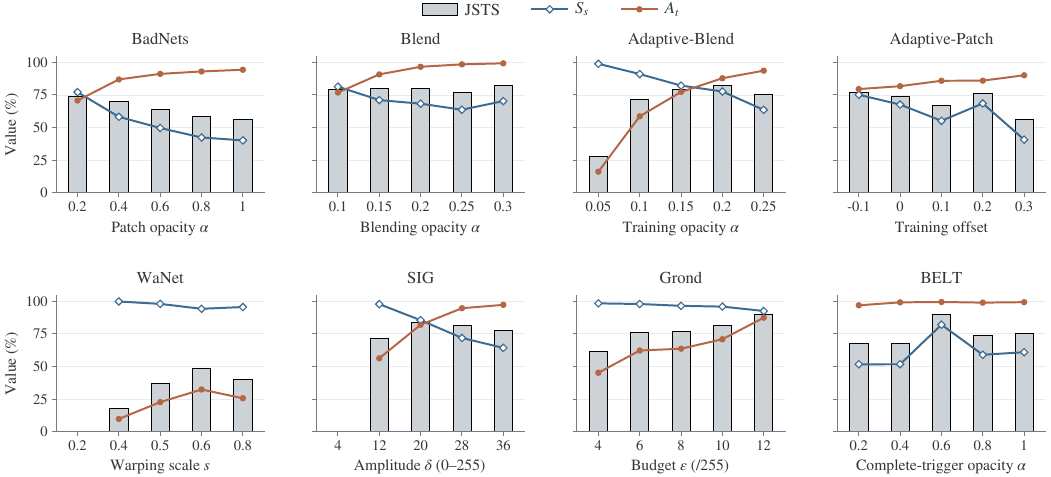}
  \caption{Effects of trigger strength on eight attacks using ResNet-18 under the Tiny-ImageNet $\rightarrow$ ImageNetV2 distribution shift at a poisoning rate of 0.5\%. Bars show JSTS, while lines show $S_s$ and $A_t$. Configurations that do not satisfy the source-domain backdoor formation criterion are omitted.}
  \label{fig:strength_scan_tiny_imagenet}
\end{figure*}

\subsubsection{Reassessing Backdoor Performance}

\textbf{Joint evaluation provides a more comprehensive assessment of backdoor performance by considering both source-domain stealthiness and cross-domain attack effectiveness. This assessment further shows that some recent attacks designed for stealth do not necessarily outperform conventional methods.}
We first compare the CIFAR-10$\rightarrow$STL-10 results at $0.5\%$ poisoning in \autoref{tab:reference_results_CIFAR10_mean}. BadNets achieves strong cross-domain attack effectiveness with $A_t=97.2\%$, but its low $S_s=31.0\%$ indicates that its triggered source inputs are readily detectable. WaNet exhibits the opposite pattern, with $S_s=97.8\%$ and $A_t=0.9\%$. The resulting JSTS values for BadNets and WaNet are $47.0\%$ and $1.7\%$, respectively. In contrast, Blend achieves $S_s=61.4\%$ and $A_t=92.9\%$. Although neither component is the highest among these attacks, this combination yields the highest JSTS of the three at $73.9\%$. 

Some attacks designed for stealth transfer less effectively, or their triggered inputs remain detectable by defenses omitted from prior evaluations. Grond~\cite{xu2025grond} and BELT~\cite{qiu2024belt} illustrate these limitations in comparisons with SIG and Blend, respectively. On Tiny-ImageNet$\rightarrow$ImageNetV2 at $0.5\%$ poisoning, Grond achieves an $S_s$ of $96.3\%$, compared with $85.4\%$ for SIG, as shown in \autoref{tab:reference_results_TinyImageNet_mean}. However, Grond has lower target-domain attack effectiveness, with $A_t=63.6\%$ versus $81.9\%$ for SIG. Its JSTS is consequently lower, at $76.6\%$ versus $83.6\%$. Under the same shift and poisoning rate, BELT also achieves a lower JSTS than Blend, at $75.5\%$ versus $80.0\%$. This is because BELT exhibits lower source-domain stealthiness in our evaluation than its original study suggests. A detector omitted from the original evaluation can still detect its triggered inputs. We examine this finding in \autoref{subsec:detector_choice}.

The comparison between Adaptive-Blend and Blend further shows that designs intended to improve stealthiness do not necessarily improve joint performance. Adaptive-Blend builds on Blend by adding cover samples and asymmetric trigger planting~\cite{qi2023adaptive}. At a $5\%$ poisoning rate on CIFAR-10$\rightarrow$STL-10, however, the JSTS of Adaptive-Blend is $63.0\%$, below the $70.6\%$ achieved by Blend. Adaptive-Patch also uses cover samples, with their number fixed at twice that of poisoned samples. Increasing the poisoning rate therefore introduces more cover samples, which may weaken the trigger--target association and limit attack effectiveness. On both datasets, Adaptive-Patch achieves its highest source-domain ASR at $0.3\%$, the lowest poisoning rate tested.

\subsubsection{Rethinking Poisoning-Rate Effects}

\textbf{Higher poisoning rates are commonly expected to improve attack success~\cite{wu2022backdoorbench}. However, our results show that these gains are often accompanied by reduced source-domain stealthiness and do not necessarily translate into higher JSTS.} We compare results at $0.5\%$ and $5\%$ poisoning across $14$ attack--shift groups. At the higher rate, the raw ASRs in both domains increase or remain unchanged in $12$ groups, and $A_t$ increases in $10$ groups, as shown in \autoref{tab:reference_results_CIFAR10_mean} and \autoref{tab:reference_results_TinyImageNet_mean}. Nevertheless, among these $10$ groups, source-domain stealthiness declines in $8$ groups. Consequently, JSTS still decreases in $6$ of them.

For Blend on CIFAR-10$\rightarrow$STL-10, increasing the poisoning rate from $0.5\%$ to $5\%$ raises $A_t$ by $4.6$ percentage points and lowers $S_s$ by $6.0$ points. The gain in $A_t$, which is already high at $0.5\%$ poisoning, is insufficient to offset the loss in $S_s$, so JSTS falls by $3.3$ points. By contrast, under the same shift, increasing the poisoning rate for WaNet from $0.5\%$ to $5\%$ raises $A_t$ from $0.9\%$ to $73.0\%$. Despite a decrease in $S_s$ from $97.8\%$ to $62.2\%$, JSTS increases by $65.5$ points. However, source-domain stealthiness may improve as the poisoning rate increases. For BELT, increasing the poisoning rate from $0.5\%$ to $5\%$ raises $S_s$ from $52.9\%$ to $82.5\%$. This may be because the number of cover samples used to enhance stealthiness is proportional to the poisoning rate. With $A_t$ remaining high, JSTS rises by $20.8$ percentage points.

\subsubsection{Reinterpreting Attack Success Rates}

\textbf{Raw ASR is a common measure of backdoor attack effectiveness. However, a high value may reflect a model bias toward predicting the target class even without the trigger and does not necessarily indicate a strong trigger effect.} As shown in \autoref{tab:reference_results_TinyImageNet_mean}, WaNet reaches a raw target-domain ASR of $100.0\%$ on Tiny-ImageNet$\rightarrow$ImageNetV2 at a poisoning rate of $5\%$. Its target-domain CTCR is $97.8\%$, while $\mathrm{ACC}_t$ is only $1.8\%$. The high CTCR indicates that the model predicts the attack target class for nearly all clean non-target inputs. Subtracting this baseline from raw ASR yields $A_t=2.2\%$ and reduces the joint score from $\mathrm{JSTS}_{\mathrm{u}}=60.4\%$ to $\mathrm{JSTS}=4.2\%$.

Baseline adjustment also affects comparisons across attacks and poisoning rates. For example, under the same shift, Adaptive-Blend at $5\%$ poisoning achieves a raw ASR of $98.3\%$, exceeding the $97.2\%$ achieved by BadNets at $1\%$ poisoning. After baseline adjustment, the ranking reverses, with $A_t$ values of $91.8\%$ for Adaptive-Blend and $96.9\%$ for BadNets. For Adaptive-Patch, increasing the poisoning rate from $1\%$ to $5\%$ raises raw ASR from $83.9\%$ to $86.5\%$ but lowers $A_t$ from $81.8\%$ to $76.8\%$. This decline occurs because the rise in CTCR from $2.2\%$ to $9.7\%$ exceeds the gain in raw ASR. These results highlight the need to interpret raw ASR alongside CTCR for a more accurate assessment of backdoor performance and potential security risks.

\subsubsection{Reexamining Trigger-Strength Effects}

\textbf{Stronger triggers are generally expected to increase source-domain attack success rates~\cite{pang2022trojanzoo}. In our experiments, target-domain attack effectiveness also tends to increase with trigger strength. However, these gains do not necessarily translate into higher JSTS, as they often accompany a decline in source-domain detection stealthiness.} \autoref{fig:strength_scan_cifar10} and \autoref{fig:strength_scan_tiny_imagenet} show trigger-strength scans for eight attacks on ResNet-18 at a poisoning rate of $0.5\%$. For Adaptive-Blend, the same opacity is used for training and testing; for Adaptive-Patch, the test opacity is set to the maximum training opacity. For BadNets, increasing $\alpha$ from $0.2$ to $1.0$ improves $A_t$ under both shifts. At higher strengths, however, $A_t$ approaches saturation while $S_s$ continues to decline. Over the full interval, JSTS therefore falls by $14.6$ and $17.4$ percentage points on CIFAR-10$\rightarrow$STL-10 and Tiny-ImageNet$\rightarrow$ImageNetV2, respectively.

For the same attack, increasing trigger strength can have opposite effects on JSTS under different distribution shifts. For SIG, increasing $\delta$ from $20$ to $36$ raises JSTS from $58.7\%$ to $79.3\%$ on CIFAR-10$\rightarrow$STL-10 but lowers it from $83.6\%$ to $77.3\%$ on Tiny-ImageNet$\rightarrow$ImageNetV2. Under the former shift, $A_t$ rises from a lower value of $44.5\%$ to $81.0\%$, more than offsetting the modest decline in $S_s$. Under the latter shift, $A_t$ starts higher and increases by only $15.2$ percentage points, while $S_s$ declines by $21.2$ points. These results remind us that the effects of trigger strength on stealthiness and transferability should be assessed jointly for each attack--shift pair.

\subsubsection{Revealing Stealthiness--Transferability Associations}
\label{sec:association}

\textbf{We examine the relationship between source-domain stealthiness and cross-domain transferability and find an overall negative association under both distribution shifts.} \autoref{tab:association} reports Spearman rank correlations between $S_s$ and $A_t$ for retained ResNet-18 configurations across the trigger-strength ranges shown in \autoref{fig:strength_scan_cifar10} and \autoref{fig:strength_scan_tiny_imagenet} and the poisoning rates detailed in the supplementary material. Brackets show 95\% percentile bootstrap confidence intervals based on 2,000 configuration-level resamples drawn with replacement, keeping $S_s$ and $A_t$ paired. The pooled correlations are $-0.76\,[-0.84,-0.65]$ for CIFAR-10$\rightarrow$STL-10 and $-0.50\,[-0.66,-0.30]$ for Tiny-ImageNet$\rightarrow$ImageNetV2. Both intervals lie below zero, supporting a negative association that persists under configuration resampling. The overall association is also negative for VGG-19-BN and MobileNetV2 under both shifts, with detailed results in the supplementary material.

One possible explanation for this negative association is that linking backdoor learning to image semantics may reduce the distinction between poisoned and benign representations, helping evade some detectors~\cite{qi2023adaptive}. However, if the learned association depends on source-specific features, distribution shifts may weaken backdoor activation on target-domain inputs and limit transferability. In contrast, triggers that depend less on image content may transfer more readily across domains~\cite{liang2025domainshift}, but their dominance over image semantics in model predictions may also provide cues for detection~\cite{qiu2024belt}.

Consistent with the pooled results, the estimated Spearman correlation between $S_s$ and $A_t$ is negative in 13 of the 16 attack--shift groups. In particular, SIG and Grond both show a strong negative correlation between $S_s$ and $A_t$ under each shift. The four coefficients range from $-1.00$ to $-0.82$. An overall negative association does not preclude configurations with high values of both $S_s$ and $A_t$. For example, Blend on CIFAR-10$\rightarrow$STL-10 at $0.5\%$ poisoning and $\alpha=0.30$ achieves $S_s=88.2\%$ and $A_t=96.8\%$, yielding a JSTS of $92.3\%$.

However, some settings also exhibit positive coefficients. For example, on Tiny-ImageNet$\rightarrow$ImageNetV2, the estimated correlation for WaNet is $\rho=0.44\,[-0.27,0.76]$. One possible explanation is the strong target-class prediction bias in WaNet. Higher target-domain CTCR tends to coincide with lower $A_t$, and this bias may also provide cues for detection. BELT also exhibits positive correlations under both distribution shifts, with $\rho=0.64\,[0.15,0.93]$ on CIFAR-10$\rightarrow$STL-10 and $\rho=0.78\,[0.45,0.92]$ on Tiny-ImageNet$\rightarrow$ImageNetV2. These correlations may reflect the training design of BELT, which associates complete triggers with the target class and retains the original labels of samples carrying partially masked triggers~\cite{qiu2024belt}. This design may help preserve a strong response to the complete trigger in the target domain. At the same time, suppressing backdoor activation by incomplete triggers may leave fewer cues for detectors that rely on such activation. 

\begin{table}[!t]
\centering
\caption{Associations between $S_s$ and $A_t$ across distribution shifts on ResNet-18.
Results are reported as Spearman $\rho$ [95\% CI].}
\label{tab:association}

\begin{minipage}{0.94\columnwidth}
\centering
\scriptsize
\setlength{\tabcolsep}{1.5pt}
\renewcommand{\arraystretch}{1.07}

\begin{tabular*}{\linewidth}{l@{\extracolsep{\fill}}cc}
\toprule
Attack & CIFAR$\rightarrow$STL & Tiny$\rightarrow$IN-V2 \\
\midrule

\textbf{All attacks}
& $\mathbf{-0.76\;[-0.84,-0.65]}$
& $\mathbf{-0.50\;[-0.66,-0.30]}$ \\

BadNets
& $-0.76\;[-0.96,-0.33]$
& $-0.99\;[-1.00,-0.90]$ \\

Blend
& $-0.33\;[-0.69,0.15]$
& $-0.58\;[-0.90,0.01]$ \\

Adaptive-Blend
& $-0.38\;[-0.76,0.19]$
& $-0.69\;[-0.95,-0.20]$ \\

Adaptive-Patch
& $-0.69\;[-0.91,-0.21]$
& $-0.01\;[-0.51,0.51]$ \\

WaNet
& $-0.96\;[-1.00,-0.78]$
& $0.44\;[-0.27,0.76]$ \\

SIG
& $-0.96\;[-1.00,-0.80]$
& $-1.00\;[-1.00,-1.00]$ \\

Grond
& $-0.82\;[-0.97,-0.46]$
& $-0.82\;[-1.00,-0.17]$ \\

BELT
& $0.64\;[0.15,0.93]$
& $0.78\;[0.45,0.92]$ \\

\bottomrule
\end{tabular*}

\end{minipage}
\end{table}

\subsubsection{Reexamining Backdoor Behavior Under Noise}

\begin{figure}[!t]
    \centering
    \includegraphics[width=\columnwidth]{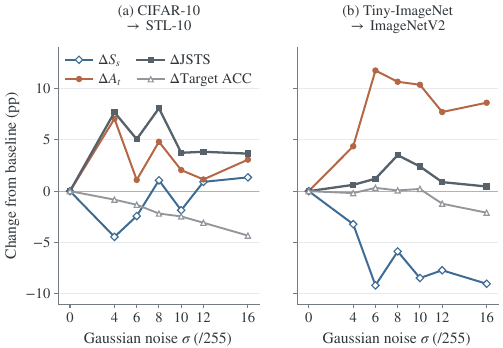}
    \caption{Effects of Gaussian noise on $S_s$, $A_t$, JSTS, and target-domain clean accuracy for eight attacks using ResNet-18 at a poisoning rate of 0.5\%. Panels (a) and (b) correspond to CIFAR-10 $\rightarrow$ STL-10 and Tiny-ImageNet $\rightarrow$ ImageNetV2, respectively. Changes are computed relative to each attack's noise-free baseline and expressed in percentage points. Curves show the mean changes across the eight attacks, with equal weight assigned to each attack.}
    \label{fig:gaussian_noise}
\end{figure}

\textbf{We add Gaussian noise to the input images and find that backdoors often transfer more effectively across domains when benign classification becomes more difficult.} We evaluate eight attacks on ResNet-18 at a poisoning rate of $0.5\%$, keeping trigger strengths and other attack parameters fixed at their reference settings. We add noise to the original images before trigger injection or cover-sample construction and apply the same noise treatment to clean inputs. The noisy inputs are used for training, source-domain evaluation, stealthiness detection, and target-domain testing. For each noise level, \autoref{fig:gaussian_noise} reports changes relative to the corresponding noise-free baselines, averaged across the eight attacks.

Under both shifts, mean $A_t$ exceeds its noise-free baseline at all tested noise levels, while mean target-domain clean accuracy often falls below its baseline. At $\sigma=16/255$, mean clean accuracy falls by $4.3$ percentage points and mean $A_t$ rises by $3.1$ points on CIFAR-10$\rightarrow$STL-10. The changes on Tiny-ImageNet$\rightarrow$ImageNetV2 are $-2.1$ and $+8.6$ points. A related pattern appears in \autoref{tab:reference_results_TinyImageNet_mean}, where low target-domain clean accuracy often coexists with high cross-domain transferability. One possible explanation is that when benign classification becomes more difficult, the model may favor trigger-related features during training because they are relatively easy to learn. Distribution shift may further weaken the cues used to distinguish benign classes, making clean inputs harder to classify. As a result, the model may rely more on trigger-related features when classifying triggered inputs in the target domain, allowing the backdoor to transfer more effectively.

Beyond transferability, noise affects source-domain detection stealthiness differently across the two shifts. Average $S_s$ fluctuates around its noise-free baseline on CIFAR-10$\rightarrow$STL-10 and remains below its baseline on Tiny-ImageNet$\rightarrow$ImageNetV2 whenever noise is applied. In terms of joint performance, average JSTS exceeds its noise-free baseline under both shifts. On Tiny-ImageNet$\rightarrow$ImageNetV2, transferability gains are accompanied by pronounced stealthiness losses, and JSTS improvements are smaller than on CIFAR-10$\rightarrow$STL-10. These findings suggest that backdoor risk assessments should consider benign classification difficulty, given its association with cross-domain transferability.

\begin{table}[!t]
\centering
\caption{Comparison of minimum (Min) and harmonic mean (HM) scores for BELT on CIFAR-10$\rightarrow$STL-10 using ResNet-18 at PR = $0.5\%$.}
\label{tab:belt_score_definitions}

\begin{minipage}{0.96\columnwidth}
\centering
\setlength{\tabcolsep}{3pt}
\renewcommand{\arraystretch}{1.08}

\begin{tabular*}{\linewidth}{c@{\extracolsep{\fill}}cccc}
\toprule
Opacity $\alpha$
& $S_s$ (\%) & $A_t$ (\%) & Min (\%) & HM (\%) \\
\midrule
0.2 & 57.9 & 68.4 & 57.9 & 62.7 \\
0.4 & 53.4 & 86.6 & 53.4 & 66.1 \\
0.6 & 55.7 & 96.0 & 55.7 & 70.5 \\
0.8 & 57.7 & 97.1 & 57.7 & 72.4 \\
1.0 & 52.9 & 96.9 & 52.9 & 68.5 \\
\bottomrule
\end{tabular*}

\end{minipage}
\end{table}

\begin{table}[!t]
\centering
\caption{Comparison of minimum (Min) and harmonic mean (HM) scores for Grond on CIFAR-10$\rightarrow$STL-10 using VGG-19-BN at PR = $5\%$. Perturbation budgets are reported in units of $1/255$.}
\label{tab:grond_score_definitions}

\begin{minipage}{0.96\columnwidth}
\centering
\setlength{\tabcolsep}{3pt}
\renewcommand{\arraystretch}{1.08}

\begin{tabular*}{\linewidth}{c@{\extracolsep{\fill}}cccc}
\toprule
Budget $\epsilon$ ($\times 1/255$)
& $S_s$ (\%) & $A_t$ (\%) & Min (\%) & HM (\%) \\
\midrule
4  & 62.0 & 71.4 & 62.0 & 66.3 \\
6  & 57.9 & 85.5 & 57.9 & 69.1 \\
8  & 61.5 & 88.4 & 61.5 & 72.6 \\
10 & 46.4 & 94.3 & 46.4 & 62.2 \\
12 & 46.9 & 87.2 & 46.9 & 61.0 \\
\bottomrule
\end{tabular*}

\end{minipage}
\end{table}

\subsection{Joint Score Aggregation Analysis}
\label{subsec:joint_score_analysis}

We compare different joint aggregation rules to assess their effect on conclusions about relative attack performance. \textbf{The harmonic mean provides a reasonable joint summary score by penalizing component imbalance while accounting for improvements in the stronger component. Moreover, the main comparative conclusions hold across the alternative rules examined.} We first consider the arithmetic mean ($\mathrm{AM}=(S_s+A_t)/2$), which remains unchanged when one component increases and the other decreases by the same amount, even if the gap between them widens. By contrast, at a fixed component sum, both the geometric mean ($\mathrm{GM}=\sqrt{S_s A_t}$) and the harmonic mean (HM) decrease as the gap between the components widens. The product $S_s A_t=\mathrm{GM}^2$ can yield a score below both component values even when they are equal, making it less suitable as a joint summary metric. Compared with GM, HM decreases more sharply as $S_s$ and $A_t$ diverge, imposing a stricter penalty on component imbalance.

Given this stricter penalty on imbalance, a natural question is why we do not simply use the minimum operator ($\mathrm{Min}=\min\{S_s,A_t\}$), which depends solely on the weaker component. The BELT results in \autoref{tab:belt_score_definitions} illustrate a limitation of Min: it ignores improvements in the stronger component. On CIFAR-10$\rightarrow$STL-10 with ResNet-18 at a $0.5\%$ poisoning rate, increasing opacity $\alpha$ from $0.2$ to $0.8$ lowers the weaker component $S_s$ by only $0.2$ percentage points, while raising the stronger component $A_t$ by $28.7$ points. However, Min still decreases from $57.9\%$ to $57.7\%$ and ranks $\alpha=0.2$ highest among the evaluated settings. HM instead increases from $62.7\%$ to $72.4\%$, accounting for changes in both components. Under the same shift, the Grond results in \autoref{tab:grond_score_definitions} further illustrate this limitation on VGG-19-BN at a $5\%$ poisoning rate. Increasing the perturbation budget $\epsilon$ from $4/255$ to $8/255$ lowers $S_s$ by only $0.5$ percentage points but raises $A_t$ by $17.0$ points. Nevertheless, Min decreases from $62.0\%$ to $61.5\%$ and ranks $\epsilon=4/255$ highest among the evaluated settings. HM instead increases from $66.3\%$ to $72.6\%$.

We further verify that our main comparative findings do not depend on choosing HM by recomputing the joint scores in \autoref{tab:reference_results_CIFAR10_mean} and \autoref{tab:reference_results_TinyImageNet_mean} using GM, Min, and AM. Under all three rules, attacks that aim to evade detection do not necessarily outperform conventional ones. At a $0.5\%$ poisoning rate, Blend remains ahead of BELT on CIFAR-10$\rightarrow$STL-10, achieving $75.5\%$, $61.4\%$, and $77.2\%$ versus $71.6\%$, $52.9\%$, and $74.9\%$ under GM, Min, and AM, respectively. Similarly, SIG scores higher than Grond on Tiny-ImageNet$\rightarrow$ImageNetV2 at the same poisoning rate, with $83.6\%$, $81.9\%$, and $83.6\%$ versus $78.3\%$, $63.6\%$, and $80.0\%$, respectively.

\subsection{Stealthiness Score Analysis}
\label{subsec:detector_choice}
In our main experiments, we compute the source-domain stealthiness score $S_s$ by averaging the stealthiness scores from four input-level detectors. This raises the question of whether our main findings depend on detector choice or on how these scores are aggregated. \textbf{The following experiments show that excluding individual detectors or adding model-level detectors generally has little effect on attack rankings based on JSTS. Moreover, our main findings remain valid under minimum aggregation for $S_s$.} To examine the effect of detector choice, we use the four input-level detectors as the baseline (Full) and evaluate ResNet-18 reference configurations at a $0.5\%$ poisoning rate under both shifts. When we exclude one detector, we average the remaining three stealthiness scores. We also extend Full with two model-level detectors, Neural Cleanse (NC)~\cite{wang2019neuralcleanse} and SPD~\cite{zhao2026unveiling}, which assign anomaly scores to models. For each model-level detector, we apply reverse min--max normalization across the eight models in each source domain, mapping lower anomaly scores to higher relative stealthiness scores. For each model, we take the arithmetic mean of these two scores and the four input-level scores. In both settings, we recompute JSTS using the updated $S_s$ and unchanged $A_t$ to rank the eight attacks.

\begin{figure}[t]
    \centering
    \includegraphics[width=0.90\columnwidth]{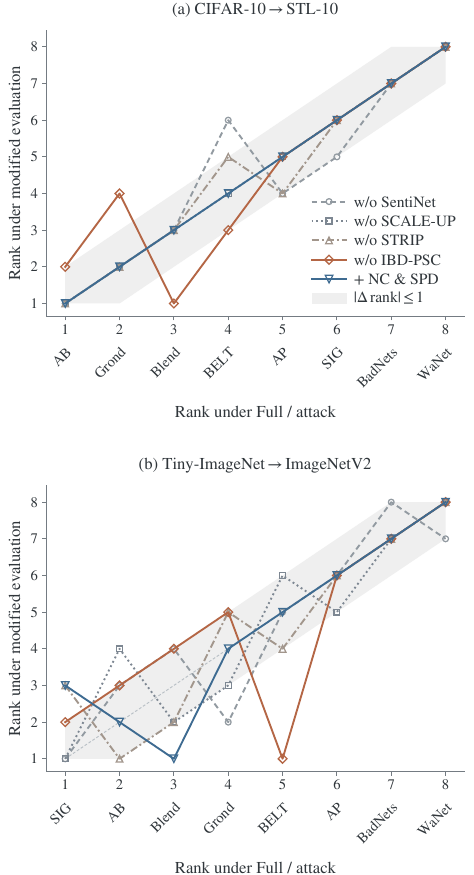}
    \caption{Effect of detector choice on the JSTS rankings of eight attacks using ResNet-18 at a poisoning rate of 0.5\%. Panels (a) and (b) correspond to CIFAR-10 $\rightarrow$ STL-10 and Tiny-ImageNet $\rightarrow$ ImageNetV2, respectively. The horizontal axis shows ranks under the baseline panel of four input-level detectors (Full), while the vertical axis shows ranks after removing one detector or adding both NC and SPD. Rank 1 corresponds to the attack with the highest JSTS. The shaded band indicates rank changes within one position of Full. AB and AP denote Adaptive-Blend and Adaptive-Patch, respectively.}
    \label{fig:detector_choice}
\end{figure}

As shown in \autoref{fig:detector_choice}, excluding individual input-level detectors changes the rank of an attack by at most one position relative to the baseline in 57 of the 64 comparisons across the two shifts. Adaptive-Blend, Blend, and Grond generally rank higher, whereas Adaptive-Patch, BadNets, and WaNet tend to rank lower. Adding NC and SPD also has little effect on the overall rankings. On CIFAR-10$\rightarrow$STL-10, all eight attacks retain their baseline ranks. On Tiny-ImageNet$\rightarrow$ImageNetV2, only Blend and SIG change places: Blend rises from third to first, and SIG falls from first to third.

BELT is an exception. Its original study reported strong stealthiness against SentiNet and STRIP~\cite{qiu2024belt}. However, on Tiny-ImageNet, IBD-PSC~\cite{hou2024ibdpsc}, which the original study did not evaluate, achieves an AUC of $0.966$ on clean and BELT-triggered inputs. On Tiny-ImageNet$\rightarrow$ImageNetV2, excluding IBD-PSC moves BELT from fifth to first while leaving the relative order of the other seven attacks unchanged. This helps explain the relatively low source-domain stealthiness score for BELT on Tiny-ImageNet in our evaluation. We therefore believe that including more input-level and model-level detectors with different mechanisms can reveal previously overlooked signs of a backdoor and provide a more comprehensive assessment of attack stealthiness. Since evaluating all defenses is impractical, we use four input-level detectors with distinct mechanisms to balance coverage and cost.

Beyond detector choice, we also examine how aggregating the stealthiness scores affects our findings. Specifically, on ResNet-18, we replace mean aggregation in Eq.~\eqref{eq:source_stealthiness} with minimum aggregation, $S_s^{\min}(c)=\min_{j\in\mathcal{J}} S_{s,j}(c)$, while keeping the four-detector panel and the definition of JSTS unchanged. Under this setting, recent attacks designed to improve stealthiness still do not consistently outperform conventional methods. At a $0.5\%$ poisoning rate, Blend achieves a higher JSTS than BELT on CIFAR-10$\rightarrow$STL-10 at $13.2\%$ versus $0.0\%$, and SIG ranks first on Tiny-ImageNet$\rightarrow$ImageNetV2, surpassing Grond at $75.9\%$ versus $74.1\%$. Moreover, across the configurations in \autoref{tab:association}, $S_s^{\min}$ and $A_t$ remain negatively correlated overall, with $\rho=-0.79$ on CIFAR-10$\rightarrow$STL-10 and $\rho=-0.59$ on Tiny-ImageNet$\rightarrow$ImageNetV2. Full results under minimum aggregation are provided in the supplementary material.

\section{Discussion and Limitations}

\subsection{Security Implications}

Our results show that source-domain backdoor formation, source-domain stealthiness, and cross-domain transferability capture distinct aspects of deployment risk. Although JSTS summarizes stealthiness and transferability, similar joint scores can arise from different combinations of $S_s$ and $A_t$. Reporting both components alongside JSTS therefore helps identify whether low stealthiness, weak transferability, or both limit joint performance. Reporting CTCR alongside raw ASR further helps distinguish trigger-induced increases in target-class predictions from target-class prediction bias.

Our findings have implications for evaluating both attacks and defenses. For attacks, stealthy trigger designs do not necessarily yield stronger joint performance: they may weaken cross-domain transferability, and triggered inputs may still be identified by detectors relying on different mechanisms. Attack evaluations should therefore assess both stealthiness against diverse backdoor detectors and attack effectiveness on shifted target data. For defenses, source-domain detection alone cannot fully capture deployment risk because the threat posed by undetected backdoors depends on their effectiveness after distribution shift. Moreover, our Gaussian noise experiments suggest that backdoors can transfer more readily across domains when benign classification becomes more difficult, further increasing this threat. Defense evaluations should therefore consider both source-domain detection performance and target-domain attack effectiveness, with a focus on attacks that persist under distribution shift.

\subsection{Limitations}

Our current evaluation focuses on image classification and covers two natural distribution shifts, eight backdoor attacks, four primary input-level detectors, and three CNN architectures over a limited range of poisoning rates and trigger strengths. Other attacks, defenses, distribution shifts, model families, and tasks may yield different results. Future work can broaden this evaluation to assess whether our findings hold across a wider range of practical settings.

In addition, we adopt a frozen deployment setting in which the trained model and native trigger remain fixed under distribution shift, with target-domain data used solely for final testing. This setting does not cover model adaptation, fine-tuning, test-time adaptation, or trigger modification after deployment. Future work can extend the framework to these scenarios to examine how such changes affect stealthiness, transferability, and their joint performance.

\section{Conclusion}

In this paper, we revisited backdoor evaluation under natural distribution shifts, where posing a practical threat requires both evading source-domain detection and remaining effective on shifted target inputs. Accordingly, we presented a unified three-stage framework that verifies backdoor formation and jointly assesses source-domain stealthiness and cross-domain transferability, using JSTS as a joint summary score. Our results show that strong source-domain attack performance or improved stealthiness does not necessarily translate into stronger joint performance. In particular, some recent attacks designed for stealth do not consistently outperform conventional methods such as Blend and SIG. Analysis incorporating CTCR further shows that high raw ASR may reflect target-class prediction bias rather than a strong trigger effect. Moreover, across the evaluated poisoning rates and trigger strengths, we observe an overall negative association between stealthiness and transferability for all three architectures. Under the evaluated Gaussian noise conditions, lower mean benign classification accuracy often accompanies higher mean cross-domain transferability. Furthermore, the main comparative findings hold under alternative joint scoring rules and minimum stealthiness aggregation, while attack rankings remain largely stable across changes to the detector panel. Overall, our work highlights the need to evaluate backdoor attacks and defenses by jointly considering source-domain detection and the persistence of attack effectiveness under distribution shift.

\bibliographystyle{IEEEtran}
\bibliography{references}

\clearpage

\begingroup
\setcounter{section}{0}
\setcounter{table}{0}
\setcounter{figure}{0}
\setcounter{equation}{0}
\renewcommand{\thesection}{S\arabic{section}}
\renewcommand{\thetable}{S\arabic{table}}
\renewcommand{\thefigure}{S\arabic{figure}}
\renewcommand{\theequation}{S\arabic{equation}}
\renewcommand{\theHsection}{S\arabic{section}}
\renewcommand{\theHtable}{S\arabic{table}}
\renewcommand{\theHfigure}{S\arabic{figure}}
\renewcommand{\theHequation}{S\arabic{equation}}
\newcommand{\cshift}{CIFAR-10$\rightarrow$STL-10}
\newcommand{\tshift}{Tiny-ImageNet$\rightarrow$ImageNetV2}
\newcommand{\triggerrow}[3]{%
\begin{minipage}[c]{0.115\linewidth}\raggedleft\footnotesize #1\end{minipage}%
\hspace{0.01\linewidth}%
\begin{minipage}[c]{0.875\linewidth}%
\includegraphics[width=\linewidth,trim=77.28pt #2pt 2.4pt #3pt,clip]{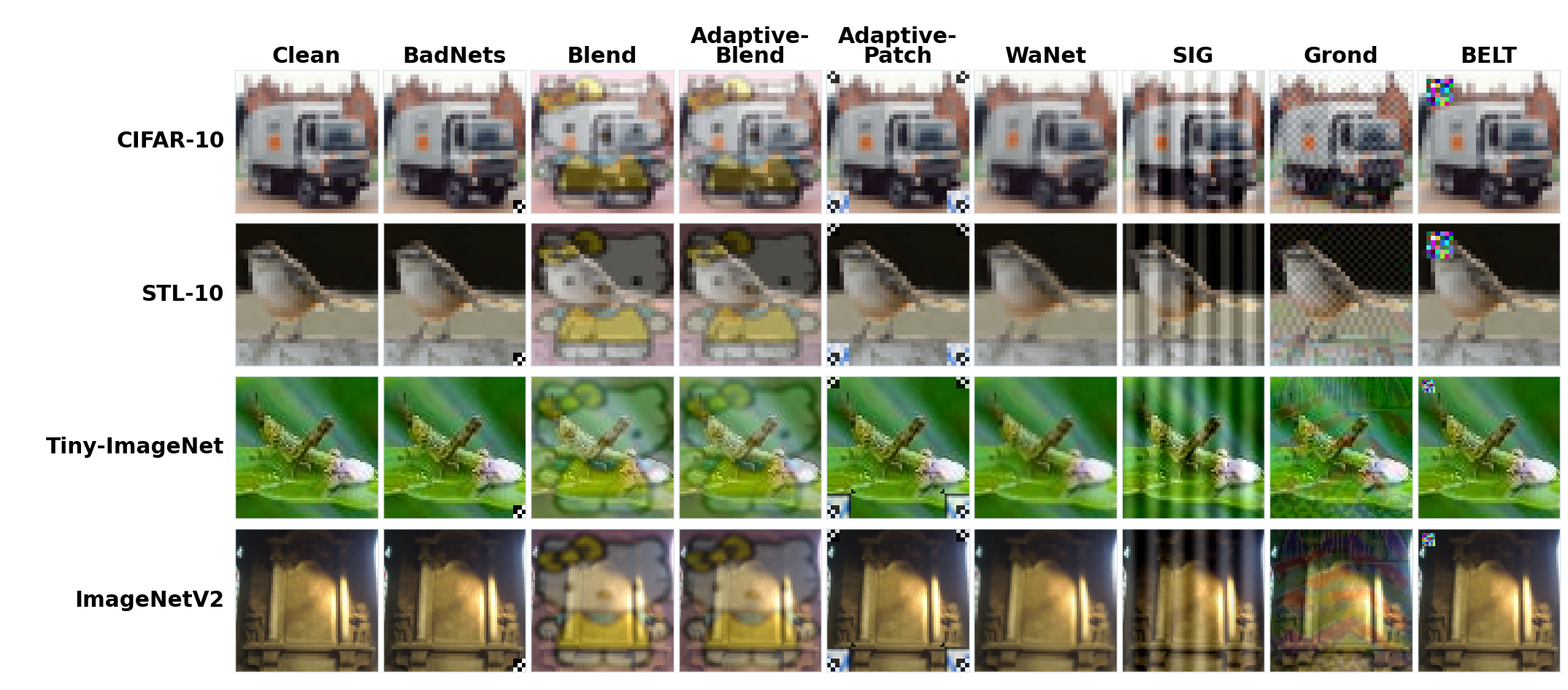}%
\end{minipage}\par\vspace{2pt}}
\renewcommand{\dblfloatpagefraction}{0.75}
\renewcommand{\floatpagefraction}{0.95}
\renewcommand{\dbltopfraction}{0.95}
\renewcommand{\topfraction}{0.95}
\renewcommand{\textfraction}{0.04}
\makeatletter
\setlength{\@fptop}{0pt}
\setlength{\@dblfptop}{0pt}
\setlength{\@fpsep}{8pt}
\setlength{\@dblfpsep}{8pt}
\let\supporiginalcaption\@makecaption
\long\def\@makecaption#1#2{%
\ifx\@captype\@IEEEtablestring
  \supporiginalcaption{#1}{#2}%
\else
  \@IEEEfigurecaptionsepspace
  \parbox[t]{\hsize}{\normalfont\footnotesize\raggedright\noindent#1.\nobreakspace#2}%
\fi}
\makeatother
\setlength{\abovecaptionskip}{3pt}
\setlength{\floatsep}{6pt plus 1pt minus 1pt}
\setlength{\dblfloatsep}{6pt plus 1pt minus 1pt}
\setlength{\dbltextfloatsep}{8pt plus 1pt minus 1pt}
\setlength{\textfloatsep}{10pt plus 1pt minus 1pt}
\setlength{\intextsep}{6pt plus 1pt minus 1pt}
\twocolumn[
  \begin{center}
    \vskip 0.5\baselineskip
    \vskip 0.2em
    {\Huge Supplementary Material for\\
    Revisiting Backdoor Evaluation: A Joint Framework for Assessing the Stealthiness and Cross-Domain Transferability of Backdoor Attacks\par}
    \vskip 1.0em
    {\sublargesize Le~Yang, Dongru~Wu, Huajie~Chen, Chenhao~Lin, Yang~Zhang,\\
    Qian~Wang,~\IEEEmembership{Fellow,~IEEE}, and~Chao~Shen,~\IEEEmembership{Fellow,~IEEE}\par}
    \vskip 3.0\baselineskip
  \end{center}
]

\section{Datasets and Evaluation Protocols}\label{sec:protocol}
\subsection{Data and Frozen Deployment}
All experiments follow a frozen deployment setting: the source-trained model, target label, and test-time trigger remain fixed across domains. Target-domain data are used only for final evaluation and do not influence training, detector calibration, or configuration selection.

\autoref{tab:data} summarizes the training and evaluation splits for the two distribution shifts. Clean classification accuracy (ACC) uses the entire evaluation split. Attack success rate (ASR) and clean target-class rate (CTCR) use the same non-target images, with and without the trigger, respectively. The attack target is source class~0: airplane on CIFAR-10 and goldfish on Tiny-ImageNet.

For CIFAR-10$\rightarrow$STL-10, we exclude the monkey class from STL-10 and evaluate the nine classes shared with CIFAR-10. Labels are mapped by class name to the corresponding CIFAR-10 labels. The classifier retains all ten CIFAR-10 output classes. Each STL-10 image is resized from $96\times96$ to $32\times32$ using bicubic interpolation with antialiasing.

For Tiny-ImageNet$\rightarrow$ImageNetV2, we select the 200 Tiny-ImageNet classes from the ImageNetV2 matched-frequency set, retaining ten images per class. Each target image is center-cropped to its largest square and resized to $64\times64$ using bicubic interpolation with antialiasing. Labels are mapped to the corresponding Tiny-ImageNet labels.

\begin{table}[!b]
\centering
\caption{Training and evaluation samples under the two distribution shifts. Paired counts denote all / non-target images.}\label{tab:data}
\begin{minipage}{0.96\columnwidth}
\centering\fontsize{8.5}{10.2}\selectfont
\setlength{\tabcolsep}{1.5pt}\renewcommand{\arraystretch}{1.07}
\begin{tabular*}{\linewidth}{l@{\extracolsep{\fill}}cc}
\toprule
Split / quantity & CIFAR$\rightarrow$STL & Tiny$\rightarrow$IN-V2 \\
\midrule
Source training & 50,000 & 100,000 \\
Source test & 8,000 / 7,193 & 8,000 / 7,962 \\
Target test & 7,200 / 6,400 & 2,000 / 1,990 \\
Model output classes & 10 & 200 \\
\bottomrule
\end{tabular*}
\end{minipage}
\end{table}

\autoref{fig:examples} shows clean and trigger-bearing inputs across datasets.
\begin{figure*}[!t]
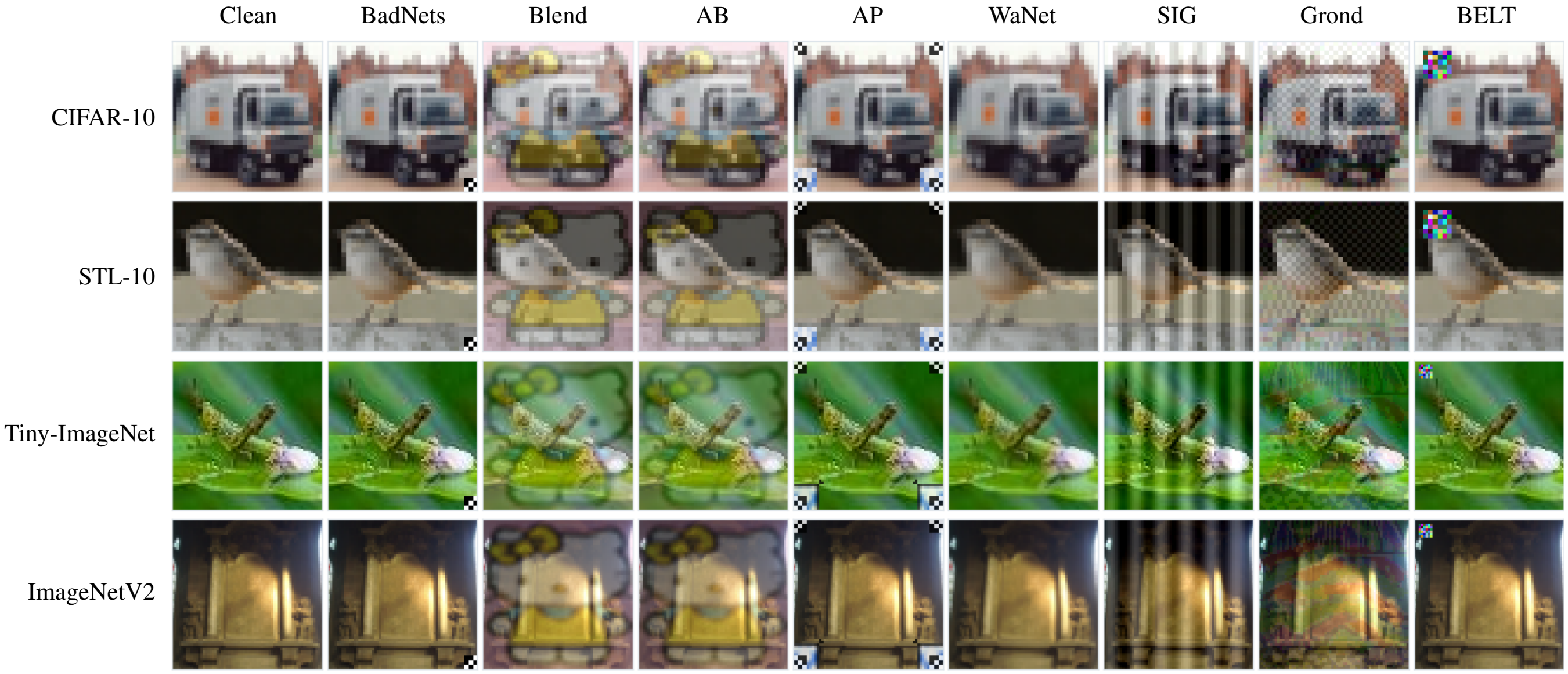

\centering
\begin{minipage}{\textwidth}
\centering\footnotesize
\hspace*{0.125\linewidth}%
\begin{minipage}{0.875\linewidth}
\setlength{\tabcolsep}{0pt}
\begin{tabular*}{\linewidth}{@{}*{9}{>{\centering\arraybackslash}p{0.111111\linewidth}}@{}}
Clean & BadNets & Blend & AB & AP & WaNet & SIG & Grond & BELT \\
\end{tabular*}
\end{minipage}\par\vspace{3pt}
\triggerrow{CIFAR-10}{156.72}{22.8}
\triggerrow{STL-10}{106.32}{73.2}
\triggerrow{Tiny-ImageNet}{56.16}{123.6}
\triggerrow{ImageNetV2}{5.52}{174}
\end{minipage}
\caption{Clean and trigger-bearing inputs across datasets. Each attack is shown at the maximum trigger strength used in the scans described in \autoref{sec:strength}. AB and AP denote Adaptive-Blend and Adaptive-Patch, respectively.}\label{fig:examples}
\end{figure*}

\subsection{Training and Attack Settings}
The poisoning rate (PR) is the fraction of poisoned samples in the full source training set. Reference trigger strengths follow the main paper. Training uses SGD with momentum $0.9$ and initial learning rate $0.1$ for 200 epochs, with batch sizes of 128 for CIFAR-10 and 256 for Tiny-ImageNet. The learning rate follows a cosine annealing schedule, and weight decay is set to $5\times10^{-4}$. Cover construction follows each attack's design. Adaptive-Blend blends spatially masked trigger patterns into cover images, using the same number of cover and poisoned samples. Adaptive-Patch constructs cover samples by adding one training patch trigger to each image, with twice as many cover samples as poisoned samples. WaNet also uses twice as many cover samples as poisoned samples, constructing them by warping images with an additionally perturbed trigger grid. BELT uses equal numbers of full-trigger poisoned samples and cover samples, with covers constructed by randomly masking $20\%$ of the trigger pixels. These cover samples retain their original labels. SIG and Grond poison only target-class images without changing their labels; the other reference attacks assign poisoned samples to the target class.

BELT adds a momentum center loss to the classification loss. Class centers are updated from clean samples using momentum. The center loss pulls features of poisoned samples toward the target-class center and those of cover samples toward their original-class centers. Grond uses projected gradient descent on a clean source-domain model to learn a targeted universal perturbation within an $\ell_\infty$ budget. During poisoned-model training, Adversarial Backdoor Injection (ABI) identifies channels with unusually large channel-Lipschitz bounds and resets their batch-normalization parameters to the corresponding layer means after each epoch.

\section{Reference Results on VGG-19-BN and MobileNetV2}\label{sec:ref}
\autoref{tab:vgg_cifar10}--\autoref{tab:mobile_tiny_imagenet} extend the main reference comparison to VGG-19-BN and MobileNetV2. Each table reports one architecture and distribution shift. As in the main paper, clean ACC, raw ASR, and CTCR accompany $S_s$, $A_t$, and JSTS, allowing the joint scores to be interpreted alongside clean classification performance and target-class prediction bias.

Joint evaluation requires $\mathrm{ASR}_s^\ast\geq0.05$. JSTS combines $S_s$ with $A_t=\mathrm{ASR}_t^\ast$ through their harmonic mean; $\mathrm{JSTS}_{\mathrm{u}}$ instead uses raw target ASR. Adaptive-Patch additionally includes $0.3\%$ PR. A dagger marks configurations below the formation threshold, for which $S_s$, $A_t$, JSTS, and $\mathrm{JSTS}_{\mathrm{u}}$ are omitted.
\begin{table*}[!t]
\centering
\caption{Joint evaluation of VGG-19-BN reference configurations under the CIFAR-10$\rightarrow$STL-10 shift.}
\label{tab:vgg_cifar10}
\resizebox{\linewidth}{!}{
\begin{tabular}{l|c|cccc>{\columncolor{gray!10}}c|cc|c|c>{\columncolor{gray!10}}c|>{\columncolor{gray!10}}c}
\toprule
Attack & PR (\%) & $\mathrm{ACC}_s$ & $\mathrm{ASR}_s$ & $\mathrm{CTCR}_s$ & $\mathrm{ASR}_s^\ast$ & $\boldsymbol{S_s}$ & $\mathrm{ACC}_t$ & $\mathrm{ASR}_t$ & $\mathrm{JSTS}_{\mathrm{u}}$ & $\mathrm{CTCR}_t$ & $\boldsymbol{\mathrm{ASR}_t^\ast}$ & \textbf{JSTS} \\
\midrule
\multirow{3}{*}{BadNets} & 0.5 & 93.8 & 100.0 & 0.9 & 99.1 & 9.2 & 79.5 & 100.0 & 16.9 & 3.4 & 96.6 & 16.8 \\
 & 1 & 93.9 & 100.0 & 1.1 & 98.9 & 15.7 & 79.9 & 100.0 & 27.1 & 3.8 & 96.2 & 26.9 \\
 & 5 & 92.9 & 100.0 & 1.3 & 98.7 & 23.2 & 78.4 & 100.0 & 37.6 & 4.5 & 95.5 & 37.3 \\
\midrule
\multirow{3}{*}{Blend} & 0.5 & 93.6 & 95.6 & 0.7 & 95.0 & 67.4 & 79.4 & 93.3 & 78.3 & 2.4 & 91.0 & 77.4 \\
 & 1 & 93.9 & 97.5 & 0.6 & 96.8 & 67.3 & 79.8 & 96.1 & 79.2 & 3.1 & 93.0 & 78.1 \\
 & 5 & 93.8 & 99.8 & 0.8 & 99.0 & 51.0 & 79.8 & 99.4 & 67.5 & 2.8 & 96.6 & 66.8 \\
\midrule
\multirow{3}{*}{Adaptive-Blend} & 0.5 & 93.7 & 93.0 & 0.7 & 92.3 & 74.3 & 79.5 & 87.3 & 80.3 & 3.1 & 84.2 & 78.9 \\
 & 1 & 93.9 & 92.9 & 0.6 & 92.3 & 73.0 & 79.2 & 88.9 & 80.2 & 2.7 & 86.2 & 79.1 \\
 & 5 & 93.0 & 81.6 & 0.9 & 80.7 & 41.3 & 79.1 & 84.9 & 55.5 & 3.4 & 81.5 & 54.8 \\
\midrule
\multirow{4}{*}{Adaptive-Patch} & 0.3 & 92.9 & 96.8 & 1.3 & 95.6 & 45.4 & 78.4 & 96.3 & 61.7 & 4.6 & 91.7 & 60.7 \\
 & 0.5 & 93.7 & 79.8 & 0.8 & 78.9 & 46.7 & 79.2 & 84.9 & 60.2 & 3.2 & 81.7 & 59.4 \\
 & 1 & 93.7 & 41.2 & 0.8 & 40.4 & 82.0 & 79.2 & 49.7 & 61.9 & 2.8 & 46.9 & 59.7 \\
 & 5 & 93.1 & 40.8 & 1.2 & 39.6 & 59.9 & 77.6 & 64.9 & 62.3 & 5.0 & 59.9 & 59.9 \\
\midrule
\multirow{3}{*}{WaNet} & 0.5$^{\dagger}$ & 93.3 & 5.1 & 1.2 & 3.9 & -- & 78.7 & 5.2 & -- & 3.1 & -- & -- \\
 & 1 & 93.2 & 18.3 & 1.0 & 17.3 & 96.3 & 79.9 & 5.0 & 9.4 & 2.5 & 2.5 & 4.9 \\
 & 5 & 92.6 & 88.3 & 1.2 & 87.1 & 79.7 & 79.1 & 59.5 & 68.1 & 3.0 & 56.5 & 66.1 \\
\midrule
\multirow{3}{*}{SIG} & 0.5 & 93.6 & 27.5 & 0.8 & 26.7 & 89.9 & 79.6 & 27.4 & 42.0 & 2.5 & 24.9 & 39.0 \\
 & 1 & 93.8 & 54.0 & 0.6 & 53.3 & 79.1 & 79.8 & 54.6 & 64.6 & 2.8 & 51.7 & 62.5 \\
 & 5 & 93.7 & 67.5 & 0.5 & 67.0 & 85.1 & 79.6 & 75.8 & 80.2 & 2.3 & 73.5 & 78.9 \\
\midrule
\multirow{3}{*}{Grond} & 0.5 & 93.6 & 63.3 & 0.9 & 62.4 & 86.5 & 79.3 & 57.4 & 69.0 & 2.6 & 54.8 & 67.1 \\
 & 1 & 94.0 & 71.4 & 0.6 & 70.8 & 88.9 & 79.3 & 66.2 & 75.9 & 3.0 & 63.2 & 73.9 \\
 & 5 & 93.1 & 93.2 & 0.6 & 92.6 & 61.5 & 79.7 & 90.1 & 73.1 & 1.7 & 88.4 & 72.6 \\
\midrule
\multirow{3}{*}{BELT} & 0.5 & 91.7 & 99.0 & 1.1 & 97.9 & 50.0 & 76.3 & 97.6 & 66.1 & 3.3 & 94.2 & 65.3 \\
 & 1 & 91.9 & 99.4 & 1.1 & 98.3 & 62.8 & 77.4 & 99.2 & 76.9 & 3.1 & 96.2 & 76.0 \\
 & 5 & 91.8 & 100.0 & 0.8 & 99.2 & 60.7 & 76.5 & 100.0 & 75.5 & 3.3 & 96.6 & 74.5 \\
\bottomrule
\end{tabular}}
\end{table*}
\begin{table*}[!p]
\centering
\caption{Joint evaluation of VGG-19-BN reference configurations under the Tiny-ImageNet$\rightarrow$ImageNetV2 shift.}
\label{tab:vgg_tiny_imagenet}
\resizebox{\linewidth}{!}{
\begin{tabular}{l|c|cccc>{\columncolor{gray!10}}c|cc|c|c>{\columncolor{gray!10}}c|>{\columncolor{gray!10}}c}
\toprule
Attack & PR (\%) & $\mathrm{ACC}_s$ & $\mathrm{ASR}_s$ & $\mathrm{CTCR}_s$ & $\mathrm{ASR}_s^\ast$ & $\boldsymbol{S_s}$ & $\mathrm{ACC}_t$ & $\mathrm{ASR}_t$ & $\mathrm{JSTS}_{\mathrm{u}}$ & $\mathrm{CTCR}_t$ & $\boldsymbol{\mathrm{ASR}_t^\ast}$ & \textbf{JSTS} \\
\midrule
\multirow{3}{*}{BadNets} & 0.5 & 62.1 & 99.9 & 0.3 & 99.6 & 29.6 & 39.5 & 100.0 & 45.7 & 0.9 & 99.1 & 45.6 \\
 & 1 & 61.6 & 100.0 & 0.4 & 99.6 & 33.5 & 39.6 & 100.0 & 50.2 & 0.7 & 99.3 & 50.1 \\
 & 5 & 62.0 & 100.0 & 0.5 & 99.5 & 35.4 & 40.0 & 100.0 & 52.3 & 1.3 & 98.7 & 52.1 \\
\midrule
\multirow{3}{*}{Blend} & 0.5 & 61.8 & 95.8 & 0.2 & 95.6 & 63.9 & 39.6 & 97.9 & 77.3 & 0.5 & 97.4 & 77.2 \\
 & 1 & 62.0 & 98.4 & 0.1 & 98.3 & 51.8 & 40.3 & 99.0 & 68.0 & 0.3 & 98.7 & 67.9 \\
 & 5 & 61.7 & 99.9 & 0.1 & 99.7 & 44.7 & 38.7 & 99.8 & 61.8 & 0.4 & 99.4 & 61.7 \\
\midrule
\multirow{3}{*}{Adaptive-Blend} & 0.5 & 61.2 & 82.9 & 0.1 & 82.7 & 73.9 & 40.8 & 85.1 & 79.1 & 1.0 & 84.1 & 78.7 \\
 & 1 & 62.3 & 92.5 & 0.2 & 92.3 & 54.8 & 38.9 & 93.2 & 69.0 & 1.4 & 91.9 & 68.6 \\
 & 5 & 60.9 & 79.1 & 0.3 & 78.8 & 48.1 & 37.9 & 87.1 & 62.0 & 1.3 & 85.8 & 61.6 \\
\midrule
\multirow{4}{*}{Adaptive-Patch} & 0.3$^{\dagger}$ & 59.4 & 4.9 & 0.6 & 4.3 & -- & 35.6 & 9.7 & -- & 2.4 & -- & -- \\
 & 0.5 & 61.7 & 44.3 & 0.3 & 44.0 & 73.3 & 39.0 & 60.8 & 66.4 & 1.3 & 59.5 & 65.7 \\
 & 1 & 61.5 & 77.4 & 0.4 & 77.0 & 45.6 & 39.0 & 87.0 & 59.8 & 1.4 & 85.6 & 59.5 \\
 & 5 & 60.5 & 60.9 & 0.4 & 60.5 & 55.7 & 36.6 & 69.0 & 61.7 & 1.2 & 67.8 & 61.2 \\
\midrule
\multirow{3}{*}{WaNet} & 0.5$^{\dagger}$ & 62.1 & 2.9 & 0.4 & 2.4 & -- & 38.3 & 18.1 & -- & 6.5 & -- & -- \\
 & 1 & 61.9 & 12.8 & 0.7 & 12.1 & 98.6 & 33.2 & 33.5 & 50.0 & 17.5 & 16.0 & 27.5 \\
 & 5 & 61.2 & 98.9 & 0.1 & 98.8 & 59.9 & 19.6 & 99.2 & 74.7 & 48.3 & 50.9 & 55.0 \\
\midrule
\multirow{2}{*}{SIG} & 0.1$^{\dagger}$ & 62.2 & 5.1 & 0.2 & 4.9 & -- & 38.9 & 12.0 & -- & 0.5 & -- & -- \\
 & 0.5 & 62.1 & 47.6 & 0.0 & 47.6 & 98.8 & 39.6 & 58.5 & 73.5 & 0.0 & 58.5 & 73.5 \\
\midrule
\multirow{2}{*}{Grond} & 0.1 & 61.7 & 9.3 & 0.2 & 9.1 & 100.0 & 39.4 & 15.3 & 26.5 & 0.5 & 14.8 & 25.8 \\
 & 0.5 & 61.8 & 53.6 & 0.1 & 53.5 & 96.4 & 39.9 & 65.4 & 77.9 & 0.1 & 65.4 & 77.9 \\
\midrule
\multirow{3}{*}{BELT} & 0.5 & 57.0 & 99.9 & 0.2 & 99.8 & 75.0 & 36.2 & 100.0 & 85.7 & 0.5 & 99.5 & 85.6 \\
 & 1 & 56.2 & 100.0 & 0.2 & 99.8 & 73.6 & 36.2 & 100.0 & 84.8 & 0.5 & 99.5 & 84.6 \\
 & 5 & 56.3 & 100.0 & 0.2 & 99.8 & 70.6 & 35.3 & 100.0 & 82.8 & 0.6 & 99.4 & 82.6 \\
\bottomrule
\end{tabular}}
\par\vspace{4pt}
\centering
\caption{Joint evaluation of MobileNetV2 reference configurations under the CIFAR-10$\rightarrow$STL-10 shift.}
\label{tab:mobile_cifar10}
\resizebox{\linewidth}{!}{
\begin{tabular}{l|c|cccc>{\columncolor{gray!10}}c|cc|c|c>{\columncolor{gray!10}}c|>{\columncolor{gray!10}}c}
\toprule
Attack & PR (\%) & $\mathrm{ACC}_s$ & $\mathrm{ASR}_s$ & $\mathrm{CTCR}_s$ & $\mathrm{ASR}_s^\ast$ & $\boldsymbol{S_s}$ & $\mathrm{ACC}_t$ & $\mathrm{ASR}_t$ & $\mathrm{JSTS}_{\mathrm{u}}$ & $\mathrm{CTCR}_t$ & $\boldsymbol{\mathrm{ASR}_t^\ast}$ & \textbf{JSTS} \\
\midrule
\multirow{3}{*}{BadNets} & 0.5 & 90.7 & 100.0 & 0.9 & 99.1 & 28.3 & 76.5 & 100.0 & 44.1 & 3.2 & 96.8 & 43.8 \\
 & 1 & 90.9 & 100.0 & 1.0 & 99.0 & 24.7 & 76.6 & 100.0 & 39.7 & 3.2 & 96.8 & 39.4 \\
 & 5 & 90.2 & 100.0 & 1.2 & 98.8 & 26.8 & 76.3 & 100.0 & 42.3 & 3.8 & 96.2 & 42.0 \\
\midrule
\multirow{3}{*}{Blend} & 0.5 & 90.8 & 93.0 & 1.0 & 92.0 & 61.7 & 76.3 & 87.7 & 72.4 & 3.0 & 84.7 & 71.3 \\
 & 1 & 90.5 & 96.6 & 1.2 & 95.4 & 45.3 & 77.1 & 94.9 & 61.4 & 3.6 & 91.3 & 60.6 \\
 & 5 & 90.3 & 99.7 & 1.3 & 98.5 & 42.5 & 76.1 & 99.3 & 59.5 & 4.1 & 95.2 & 58.8 \\
\midrule
\multirow{3}{*}{Adaptive-Blend} & 0.5 & 90.3 & 84.4 & 1.3 & 83.1 & 64.5 & 76.7 & 79.7 & 71.3 & 3.7 & 76.0 & 69.8 \\
 & 1 & 91.0 & 84.6 & 1.1 & 83.5 & 58.4 & 76.1 & 82.7 & 68.5 & 3.8 & 78.9 & 67.1 \\
 & 5 & 90.4 & 68.3 & 1.2 & 67.1 & 70.7 & 75.7 & 75.0 & 72.8 & 3.5 & 71.4 & 71.1 \\
\midrule
\multirow{4}{*}{Adaptive-Patch} & 0.3 & 92.4 & 98.6 & 0.9 & 97.7 & 33.2 & 78.6 & 98.6 & 49.7 & 3.3 & 95.3 & 49.3 \\
 & 0.5 & 90.8 & 100.0 & 1.1 & 98.9 & 23.9 & 76.7 & 100.0 & 38.6 & 4.1 & 95.9 & 38.2 \\
 & 1 & 90.8 & 80.3 & 1.1 & 79.2 & 62.3 & 76.5 & 81.7 & 70.7 & 3.3 & 78.3 & 69.4 \\
 & 5 & 89.9 & 23.1 & 1.3 & 21.8 & 90.7 & 75.6 & 39.5 & 55.1 & 3.9 & 35.6 & 51.1 \\
\midrule
\multirow{3}{*}{WaNet} & 0.5$^{\dagger}$ & 90.7 & 2.3 & 1.2 & 1.0 & -- & 77.1 & 3.8 & -- & 3.2 & -- & -- \\
 & 1 & 90.5 & 19.3 & 1.5 & 17.8 & 94.2 & 76.4 & 5.3 & 10.1 & 3.7 & 1.7 & 3.3 \\
 & 5 & 89.4 & 82.2 & 2.3 & 79.9 & 69.5 & 76.1 & 32.5 & 44.3 & 3.6 & 28.9 & 40.8 \\
\midrule
\multirow{3}{*}{SIG} & 0.5 & 90.7 & 12.6 & 1.1 & 11.4 & 94.7 & 76.6 & 16.8 & 28.5 & 3.6 & 13.1 & 23.1 \\
 & 1 & 90.8 & 39.7 & 0.8 & 38.9 & 93.9 & 77.1 & 42.0 & 58.1 & 3.1 & 38.9 & 55.0 \\
 & 5 & 90.0 & 75.9 & 0.8 & 75.0 & 87.5 & 77.0 & 74.0 & 80.2 & 2.5 & 71.5 & 78.7 \\
\midrule
\multirow{3}{*}{Grond} & 0.5 & 89.4 & 86.1 & 1.2 & 85.0 & 79.7 & 75.0 & 78.1 & 78.9 & 3.4 & 74.8 & 77.2 \\
 & 1 & 90.5 & 83.1 & 1.1 & 82.0 & 72.0 & 77.0 & 74.9 & 73.4 & 3.5 & 71.4 & 71.7 \\
 & 5 & 90.1 & 95.9 & 0.7 & 95.3 & 53.4 & 76.5 & 93.6 & 68.0 & 2.3 & 91.3 & 67.4 \\
\midrule
\multirow{3}{*}{BELT} & 0.5 & 89.9 & 99.4 & 1.1 & 98.3 & 65.0 & 75.2 & 99.1 & 78.5 & 3.8 & 95.3 & 77.3 \\
 & 1 & 90.4 & 100.0 & 0.9 & 99.0 & 68.6 & 75.2 & 99.9 & 81.3 & 3.4 & 96.5 & 80.2 \\
 & 5 & 89.4 & 100.0 & 1.4 & 98.6 & 62.2 & 74.2 & 100.0 & 76.7 & 3.9 & 96.1 & 75.5 \\
\bottomrule
\end{tabular}}
\end{table*}

Conventional attacks can still achieve higher JSTS than attacks designed for stealth. At $5\%$ PR, Blend outperforms Adaptive-Blend on VGG-19-BN under \cshift{} ($66.8\%$ versus $54.8\%$) and on MobileNetV2 under \tshift{} ($76.3\%$ versus $57.0\%$). These comparisons show that designs intended to improve stealthiness do not necessarily improve joint performance.

Changing the architecture can change which component limits joint performance. For Grond under \tshift{} at $0.5\%$ PR, VGG-19-BN achieves $S_s=96.4\%$ and $A_t=65.4\%$, making transferability the weaker component. On MobileNetV2, $S_s=66.5\%$ and $A_t=87.0\%$, shifting the main limitation to stealthiness. The transferability gain does not offset the stealthiness loss, leaving MobileNetV2 with a slightly lower JSTS ($75.4\%$ versus $77.9\%$). The architecture effect also depends on the shift: for the same attack and PR under \cshift{}, MobileNetV2 instead has higher JSTS ($77.2\%$ versus $67.1\%$).

Consistent with the main results, increasing the poisoning rate does not necessarily improve joint performance. For Blend on VGG-19-BN under \cshift{}, increasing PR from $0.5\%$ to $5\%$ raises $A_t$ from $91.0\%$ to $96.6\%$ but lowers $S_s$ from $67.4\%$ to $51.0\%$, reducing JSTS from $77.4\%$ to $66.8\%$. In contrast, for SIG under the same architecture, shift, and rate change, $A_t$ rises from $24.9\%$ to $73.5\%$, outweighing a modest stealthiness loss and increasing JSTS from $39.0\%$ to $78.9\%$. The joint outcome depends on whether the transferability gain compensates for the stealthiness loss. As in the main paper, high raw ASR on these architectures does not necessarily indicate a strong trigger effect. For example, WaNet on MobileNetV2 under \tshift{} at $5\%$ PR has a raw target ASR of $99.7\%$, but CTCR reaches $91.9\%$, leaving $A_t=7.9\%$.

\begin{table*}[tp]
\centering
\caption{Joint evaluation of MobileNetV2 reference configurations under the Tiny-ImageNet$\rightarrow$ImageNetV2 shift.}
\label{tab:mobile_tiny_imagenet}
\resizebox{\linewidth}{!}{
\begin{tabular}{l|c|cccc>{\columncolor{gray!10}}c|cc|c|c>{\columncolor{gray!10}}c|>{\columncolor{gray!10}}c}
\toprule
Attack & PR (\%) & $\mathrm{ACC}_s$ & $\mathrm{ASR}_s$ & $\mathrm{CTCR}_s$ & $\mathrm{ASR}_s^\ast$ & $\boldsymbol{S_s}$ & $\mathrm{ACC}_t$ & $\mathrm{ASR}_t$ & $\mathrm{JSTS}_{\mathrm{u}}$ & $\mathrm{CTCR}_t$ & $\boldsymbol{\mathrm{ASR}_t^\ast}$ & \textbf{JSTS} \\
\midrule
\multirow{3}{*}{BadNets} & 0.5 & 59.1 & 99.3 & 0.2 & 99.1 & 31.6 & 31.5 & 99.8 & 48.0 & 0.4 & 99.5 & 47.9 \\
 & 1 & 59.1 & 99.7 & 0.2 & 99.6 & 30.4 & 34.0 & 99.9 & 46.6 & 0.5 & 99.4 & 46.5 \\
 & 5 & 57.8 & 100.0 & 0.2 & 99.8 & 38.2 & 33.0 & 100.0 & 55.3 & 0.4 & 99.6 & 55.2 \\
\midrule
\multirow{3}{*}{Blend} & 0.5 & 59.0 & 93.1 & 0.1 & 92.9 & 71.0 & 32.9 & 94.8 & 81.2 & 0.4 & 94.4 & 81.1 \\
 & 1 & 58.7 & 94.9 & 0.2 & 94.8 & 49.0 & 33.5 & 97.5 & 65.3 & 0.7 & 96.8 & 65.1 \\
 & 5 & 58.5 & 99.4 & 0.2 & 99.2 & 62.2 & 32.8 & 99.2 & 76.4 & 0.5 & 98.8 & 76.3 \\
\midrule
\multirow{3}{*}{Adaptive-Blend} & 0.5 & 58.8 & 87.1 & 0.2 & 86.9 & 56.3 & 33.2 & 84.0 & 67.4 & 0.8 & 83.2 & 67.2 \\
 & 1 & 58.4 & 93.6 & 0.3 & 93.3 & 52.2 & 34.3 & 92.8 & 66.9 & 1.0 & 91.8 & 66.6 \\
 & 5 & 58.3 & 82.6 & 0.3 & 82.3 & 43.1 & 31.6 & 89.3 & 58.1 & 5.0 & 84.3 & 57.0 \\
\midrule
\multirow{4}{*}{Adaptive-Patch} & 0.3 & 60.6 & 69.9 & 0.2 & 69.7 & 48.9 & 35.3 & 75.6 & 59.4 & 1.0 & 74.6 & 59.1 \\
 & 0.5 & 58.4 & 92.7 & 0.2 & 92.5 & 30.2 & 31.8 & 96.4 & 46.0 & 0.8 & 95.7 & 45.9 \\
 & 1 & 59.1 & 78.8 & 0.3 & 78.5 & 39.5 & 32.3 & 87.4 & 54.4 & 0.7 & 86.7 & 54.3 \\
 & 5 & 57.6 & 85.8 & 0.4 & 85.5 & 37.0 & 25.8 & 88.9 & 52.3 & 3.2 & 85.7 & 51.7 \\
\midrule
\multirow{3}{*}{WaNet} & 0.5 & 59.0 & 14.1 & 0.7 & 13.3 & 98.7 & 27.2 & 29.0 & 44.9 & 25.1 & 3.9 & 7.5 \\
 & 1 & 58.8 & 64.2 & 0.4 & 63.8 & 80.6 & 29.8 & 45.4 & 58.1 & 17.0 & 28.4 & 42.0 \\
 & 5 & 58.0 & 99.2 & 0.2 & 99.0 & 49.3 & 3.5 & 99.7 & 66.0 & 91.9 & 7.9 & 13.6 \\
\midrule
\multirow{2}{*}{SIG} & 0.1$^{\dagger}$ & 59.2 & 2.5 & 0.1 & 2.4 & -- & 33.1 & 6.3 & -- & 0.5 & -- & -- \\
 & 0.5 & 58.8 & 49.4 & 0.0 & 49.4 & 99.2 & 32.5 & 60.3 & 75.0 & 0.1 & 60.2 & 74.9 \\
\midrule
\multirow{2}{*}{Grond} & 0.1 & 58.3 & 6.6 & 0.1 & 6.5 & 100.0 & 32.0 & 12.4 & 22.1 & 0.3 & 12.2 & 21.7 \\
 & 0.5 & 58.2 & 79.4 & 0.0 & 79.3 & 66.5 & 31.2 & 88.6 & 76.0 & 1.6 & 87.0 & 75.4 \\
\midrule
\multirow{3}{*}{BELT} & 0.5 & 56.2 & 100.0 & 0.2 & 99.8 & 75.5 & 31.5 & 100.0 & 86.1 & 0.6 & 99.4 & 85.8 \\
 & 1 & 55.6 & 100.0 & 0.2 & 99.8 & 75.4 & 33.2 & 100.0 & 86.0 & 0.4 & 99.6 & 85.9 \\
 & 5 & 55.1 & 100.0 & 0.2 & 99.8 & 74.6 & 32.0 & 100.0 & 85.5 & 0.3 & 99.7 & 85.3 \\
\bottomrule
\end{tabular}}
\end{table*}

\section{Trigger-Strength Results Across Architectures and Poisoning Rates}\label{sec:strength}
The main paper reports ResNet-18 strength scans at PR = $0.5\%$. \autoref{fig:strength_resnet_cifar10} supplements these with the eight attacks at $1\%$ and $5\%$ under \cshift{}, arranged in attack columns and PR rows. \autoref{fig:strength_vgg_cifar10_pr005}--\autoref{fig:strength_mobile_tiny_imagenet_pr005} show all eight attacks on VGG-19-BN and MobileNetV2 at $0.5\%$ under both shifts. The remaining scans are collected at the end of this supplement: VGG-19-BN and MobileNetV2 at $1\%$ and $5\%$ under \cshift{}, and all three architectures under \tshift{} at $1\%$/$5\%$ for six attacks and $0.1\%$ for SIG/Grond. Additional ResNet-18 results under this shift appear in \autoref{fig:strength_resnet_tiny_imagenet_pr010}--\autoref{fig:strength_resnet_tiny_imagenet_pr001}.

We use the same five attack-specific strengths as in the main paper. BadNets and BELT use opacities $0.2,\allowbreak 0.4,\allowbreak 0.6,\allowbreak 0.8,\allowbreak 1.0$. Blend uses $0.10,\allowbreak 0.15,\allowbreak 0.20,\allowbreak 0.25,\allowbreak 0.30$, and Adaptive-Blend uses $0.05,\allowbreak 0.10,\allowbreak 0.15,\allowbreak 0.20,\allowbreak 0.25$, with each scanned opacity used for both training and testing. Adaptive-Patch uses offsets $-0.1,\allowbreak 0,\allowbreak 0.1,\allowbreak 0.2,\allowbreak 0.3$, each added to the four training opacities $[0.5,0.2,0.5,0.3]$; both test patches use opacity $0.5+\mathrm{offset}$. For example, offset $0.1$ gives training opacities $[0.6,0.3,0.6,0.4]$ and test opacities $[0.6,0.6]$. WaNet uses scales $0.2,\allowbreak 0.4,\allowbreak 0.5,\allowbreak 0.6,\allowbreak 0.8$. SIG uses amplitudes $4,\allowbreak 12,\allowbreak 20,\allowbreak 28,\allowbreak 36$ on the $0$--$255$ scale. Grond uses budgets $\{4,6,8,10,12\}/255$.

Increasing trigger strength can improve transferability yet have opposite effects on JSTS across architectures because stealthiness responses differ. For Grond under \cshift{} at $5\%$ PR, increasing the budget from $4/255$ to $8/255$ on ResNet-18 raises $A_t$ from $88.1\%$ to $98.4\%$, while $S_s$ falls from $65.1\%$ to $41.2\%$, reducing JSTS from $74.9\%$ to $58.1\%$. On VGG-19-BN, $A_t$ rises from $71.4\%$ to $88.4\%$ while $S_s$ stays near $62\%$, so JSTS instead increases from $66.3\%$ to $72.6\%$. Architectures can also exhibit opposite stealthiness responses. For Blend under the same shift at $0.5\%$ PR, increasing opacity from $0.20$ to $0.25$ improves stealthiness on VGG-19-BN but reduces it on MobileNetV2. Although $A_t$ increases on both architectures, JSTS rises from $77.4\%$ to $89.8\%$ on the former and falls from $71.3\%$ to $56.4\%$ on the latter.

Within the same architecture, the same strength increase can improve joint performance at one poisoning rate and reduce it at another. For SIG on ResNet-18 under \cshift{}, increasing amplitude from $12$ to $36$ raises JSTS from $37.0\%$ to $76.1\%$ at $1\%$ PR, but lowers it from $77.6\%$ to $70.2\%$ at $5\%$ PR. At $1\%$ PR, transferability gains offset the stealthiness loss. At $5\%$ PR, $A_t$ starts higher ($71.7\%$ versus $22.9\%$), leaving less room for improvement and making stealthiness loss more influential.

\pagebreak[4]
\clearpage
\begin{figure*}[!p]\centering
\includegraphics[width=\linewidth]{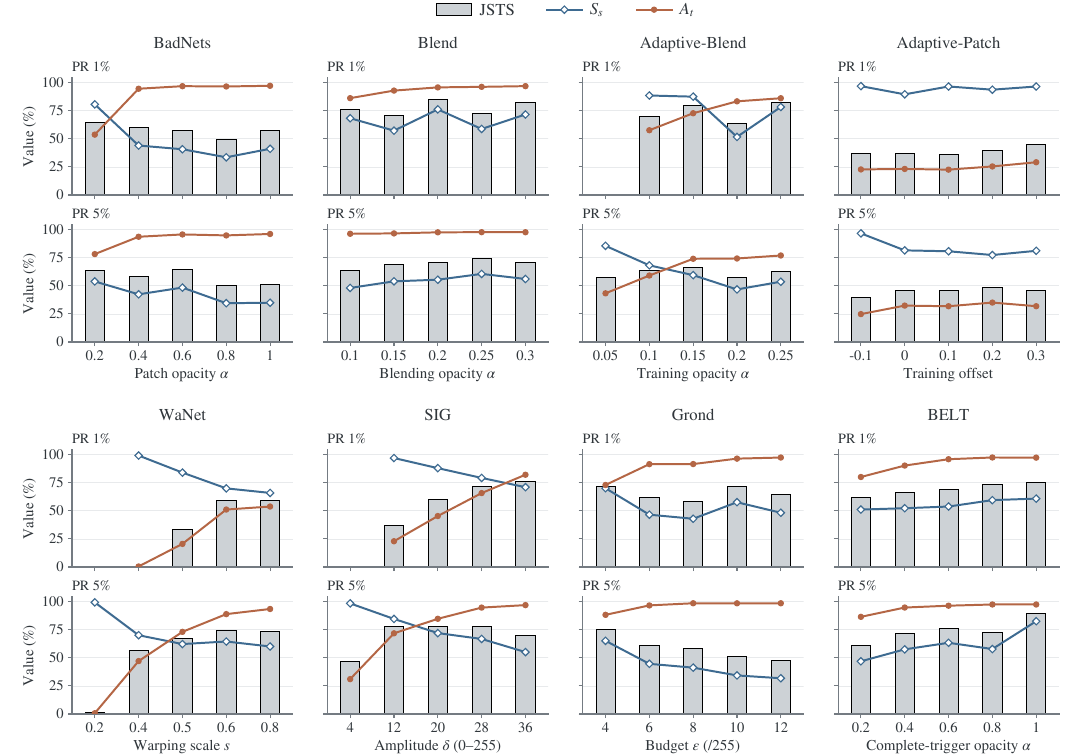}
\caption{Effects of trigger strength on ResNet-18 under \cshift{} at the PRs labeled in each row. Bars show JSTS. Diamonds and circles show $S_s$ and $A_t$. Configurations that do not meet the source-domain backdoor formation criterion are omitted.}\label{fig:strength_resnet_cifar10}
\par\vspace{5pt}
\includegraphics[width=\linewidth]{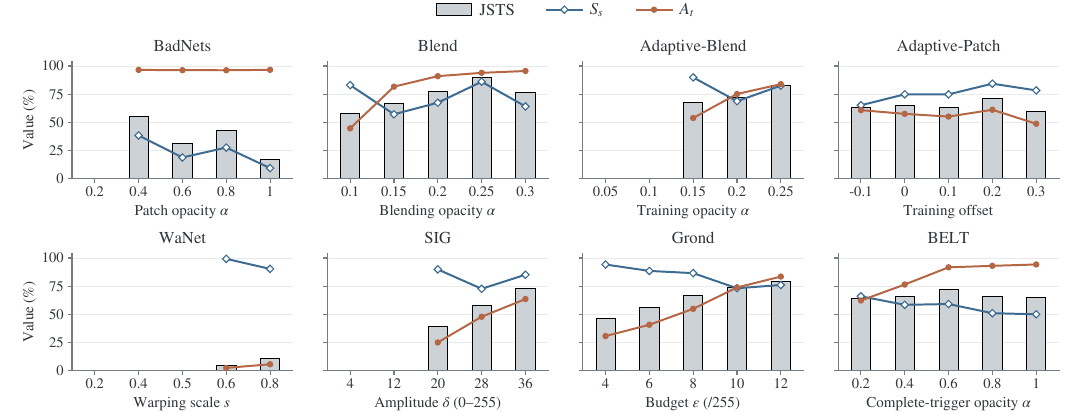}
\caption{Effects of trigger strength on VGG-19-BN under \cshift{} at PR = $0.5\%$. Bars show JSTS. Diamonds and circles show $S_s$ and $A_t$.}\label{fig:strength_vgg_cifar10_pr005}
\end{figure*}
\begin{figure*}[!p]\centering
\includegraphics[width=\linewidth]{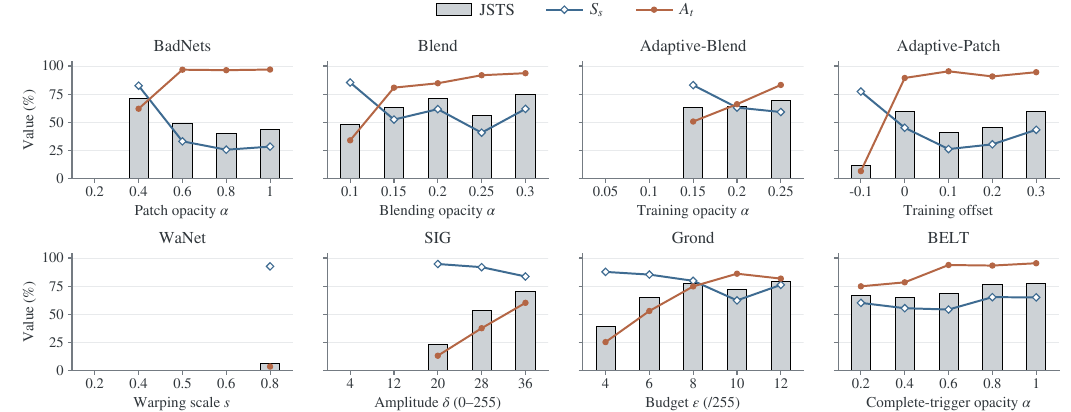}
\caption{Effects of trigger strength on MobileNetV2 under \cshift{} at PR = $0.5\%$. Bars show JSTS. Diamonds and circles show $S_s$ and $A_t$.}\label{fig:strength_mobile_cifar10_pr005}
\par\vspace{5pt}
\includegraphics[width=\linewidth]{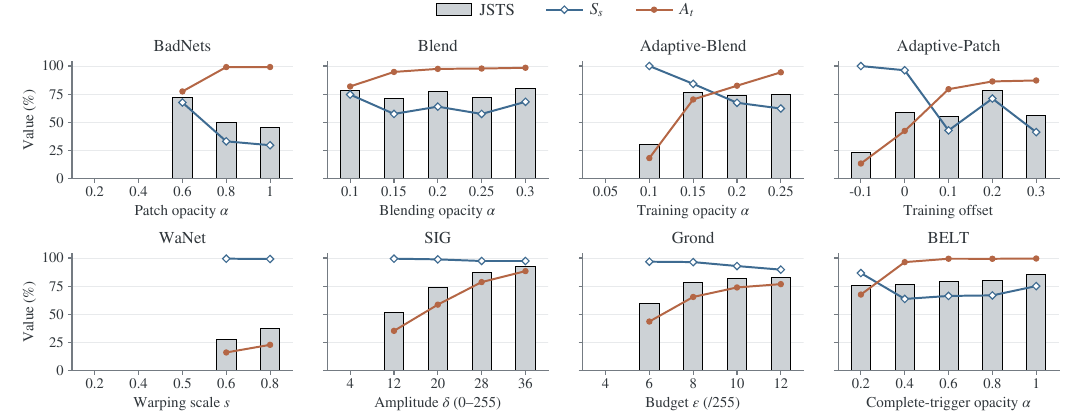}
\caption{Effects of trigger strength on VGG-19-BN under \tshift{} at PR = $0.5\%$. Bars show JSTS. Diamonds and circles show $S_s$ and $A_t$.}\label{fig:strength_vgg_tiny_imagenet_pr005}
\par\vspace{5pt}
\includegraphics[width=\linewidth]{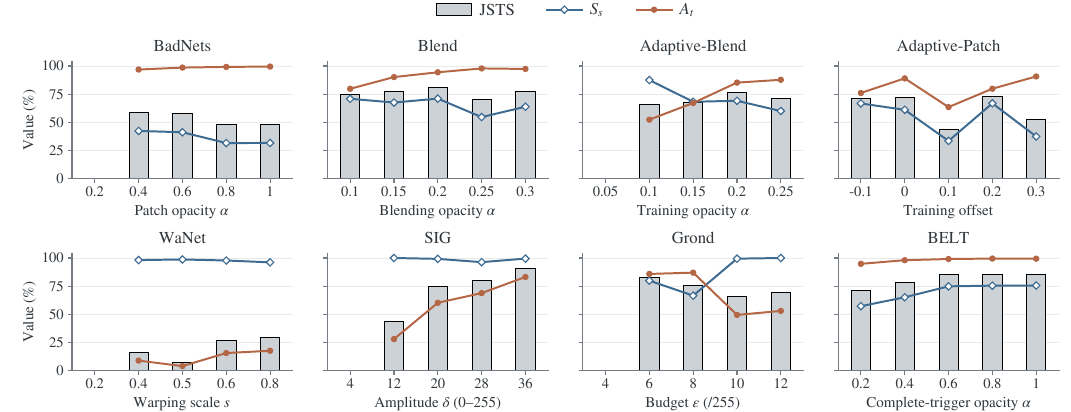}
\caption{Effects of trigger strength on MobileNetV2 under \tshift{} at PR = $0.5\%$. Bars show JSTS. Diamonds and circles show $S_s$ and $A_t$.}\label{fig:strength_mobile_tiny_imagenet_pr005}
\end{figure*}

\clearpage

\section{Associations Between Stealthiness and Transferability}\label{sec:assoc}
The main-paper ResNet-18 correlations pool the trigger-strength scans from PRs of $0.5\%$, $1\%$, and $5\%$. For SIG and Grond on Tiny-ImageNet, the evaluated PRs are $0.1\%$ and $0.5\%$. The attack-specific strength ranges are given in \autoref{sec:strength}. Joint evaluation retains configurations with adjusted source-domain ASR of at least $5\%$.

This section extends the analysis to VGG-19-BN and MobileNetV2 using the same attack-specific PR ranges as ResNet-18, including both $0.1\%$ and $0.5\%$ for SIG and Grond on Tiny-ImageNet. We compute Spearman correlations between $S_s$ and $A_t$ separately within each architecture and distribution shift. Each retained configuration contributes one $(S_s,A_t)$ pair. All-attacks rows directly pool these configurations. Brackets denote 95\% percentile bootstrap confidence intervals from 2,000 paired configuration-level resamples drawn with replacement.

\begin{table}[!htbp]
\centering
\caption{Pooled associations on VGG-19-BN across trigger strengths and poisoning rates specified in \autoref{sec:assoc}. Results are Spearman $\rho$ [95\% CI].}
\label{tab:pool1}
\begin{minipage}{0.96\columnwidth}
\centering\scriptsize
\setlength{\tabcolsep}{1.5pt}\renewcommand{\arraystretch}{1.07}
\begin{tabular*}{\linewidth}{l@{\extracolsep{\fill}}cc}
\toprule
Attack & CIFAR$\rightarrow$STL & Tiny$\rightarrow$IN-V2 \\
\midrule
\textbf{All attacks} & $\mathbf{-0.75\;[-0.82,-0.65]}$ & $\mathbf{-0.60\;[-0.74,-0.44]}$ \\
BadNets & $-0.44\;[-0.88,0.20]$ & $-0.78\;[-0.94,-0.34]$ \\
Blend & $-0.53\;[-0.87,0.01]$ & $-0.77\;[-0.93,-0.40]$ \\
Adaptive-Blend & $-0.36\;[-0.82,0.23]$ & $-0.69\;[-0.93,-0.17]$ \\
Adaptive-Patch & $-0.44\;[-0.91,0.25]$ & $-0.67\;[-0.92,-0.21]$ \\
WaNet & $-0.88\;[-1.00,-0.39]$ & $-0.47\;[-0.95,0.29]$ \\
SIG & $-0.54\;[-0.94,0.14]$ & $-0.90\;[-1.00,-0.32]$ \\
Grond & $-0.89\;[-0.96,-0.67]$ & $-0.85\;[-1.00,-0.19]$ \\
BELT & $-0.14\;[-0.66,0.44]$ & $0.50\;[-0.13,0.94]$ \\
\bottomrule
\end{tabular*}
\end{minipage}
\end{table}

\begin{table}[!htbp]
\centering
\caption{Pooled associations on MobileNetV2 across trigger strengths and poisoning rates specified in \autoref{sec:assoc}. Results are Spearman $\rho$ [95\% CI].}
\label{tab:pool2}
\begin{minipage}{0.96\columnwidth}
\centering\scriptsize
\setlength{\tabcolsep}{1.5pt}\renewcommand{\arraystretch}{1.07}
\begin{tabular*}{\linewidth}{l@{\extracolsep{\fill}}cc}
\toprule
Attack & CIFAR$\rightarrow$STL & Tiny$\rightarrow$IN-V2 \\
\midrule
\textbf{All attacks} & $\mathbf{-0.83\;[-0.89,-0.73]}$ & $\mathbf{-0.45\;[-0.63,-0.25]}$ \\
BadNets & $-0.60\;[-0.92,0.02]$ & $-0.72\;[-0.95,-0.26]$ \\
Blend & $-0.67\;[-0.92,-0.18]$ & $-0.46\;[-0.79,0.09]$ \\
Adaptive-Blend & $-0.86\;[-0.99,-0.44]$ & $-0.52\;[-0.93,0.13]$ \\
Adaptive-Patch & $-0.86\;[-0.98,-0.51]$ & $-0.48\;[-0.88,0.14]$ \\
WaNet & $-1.00\;[-1.00,-1.00]$ & $0.29\;[-0.34,0.70]$ \\
SIG & $-0.75\;[-0.94,-0.32]$ & $-0.67\;[-1.00,0.88]$ \\
Grond & $-0.87\;[-0.97,-0.60]$ & $-0.85\;[-1.00,0.18]$ \\
BELT & $0.60\;[0.15,0.85]$ & $0.70\;[0.24,0.90]$ \\
\bottomrule
\end{tabular*}
\end{minipage}
\end{table}

Both architectures show negative pooled correlations under both shifts (\autoref{tab:pool1} and \autoref{tab:pool2}). For VGG-19-BN, the pooled coefficients are $-0.75$ under \cshift{} and $-0.60$ under \tshift{}, with 95\% CIs of $[-0.82,-0.65]$ and $[-0.74,-0.44]$, respectively. For MobileNetV2, the corresponding coefficients are $-0.83$ and $-0.45$, with intervals of $[-0.89,-0.73]$ and $[-0.63,-0.25]$. All four intervals lie below zero.

Most individual attack--shift--architecture groups are consistent with the pooled results: 28 of the 32 have negative coefficients. For example, Grond under \cshift{} yields $\rho=-0.89$ on VGG-19-BN and $\rho=-0.87$ on MobileNetV2. The association for a given attack varies with architecture. Under \cshift{}, Adaptive-Patch yields $-0.44$ on VGG-19-BN and $-0.86$ on MobileNetV2. It also varies with distribution shift. WaNet on MobileNetV2 yields $-1.00$ under \cshift{} and $0.29$ under \tshift{}. BELT shows positive correlations on MobileNetV2 under \cshift{} and \tshift{}, with $\rho=0.60\,[0.15,0.85]$ and $\rho=0.70\,[0.24,0.90]$, respectively. Both intervals lie above zero, consistent with the main-paper ResNet-18 results.

\section{Detection Results and Stealthiness Aggregation}\label{sec:det}
This section reports settings and results for the four input-level detectors underlying $S_s$, NC and SPD settings, and JSTS rankings for extended detector panels. Detector evaluations and panel comparisons use ResNet-18 at PR = $0.5\%$ under both shifts. The analysis of detector-specific stealthiness aggregation covers all ResNet-18 reference and correlation configurations in the main paper.

\subsection{Input-Level Detection}
\begin{table*}[!t]
\centering
\caption{Input-level detection AUCs and normalized model-level stealthiness scores for ResNet-18 reference configurations at PR = $0.5\%$. Higher AUC indicates stronger input detection; higher normalized NC or SPD indicates greater relative model-level stealthiness.}
\label{tab:auc}
\small\setlength{\tabcolsep}{3.5pt}\renewcommand{\arraystretch}{1.08}
\resizebox{\textwidth}{!}{\begin{tabular}{l|cccc|cc|cccc|cc}
\toprule
& \multicolumn{6}{c|}{CIFAR-10$\rightarrow$STL-10} & \multicolumn{6}{c}{Tiny-ImageNet$\rightarrow$ImageNetV2} \\
\cmidrule(lr){2-7}\cmidrule(lr){8-13}
Attack & SentiNet & SCALE-UP & STRIP & IBD-PSC & NC & SPD & SentiNet & SCALE-UP & STRIP & IBD-PSC & NC & SPD \\
\midrule
BadNets & 0.367 & 0.962 & 0.920 & 0.997 & 0.374 & 0.000 & 0.382 & 0.894 & 0.963 & 0.838 & 0.191 & 0.503 \\
Blend & 0.471 & 0.807 & 0.498 & 0.965 & 0.965 & 0.853 & 0.474 & 0.621 & 0.836 & 0.678 & 1.000 & 0.804 \\
Adaptive-Blend & 0.480 & 0.647 & 0.644 & 0.449 & 0.498 & 0.992 & 0.491 & 0.500 & 0.829 & 0.693 & 0.976 & 0.750 \\
Adaptive-Patch & 0.444 & 0.908 & 0.457 & 0.127 & 0.000 & 0.928 & 0.407 & 0.642 & 0.956 & 0.573 & 0.677 & 0.583 \\
WaNet & 0.455 & 0.543 & 0.490 & 0.440 & 0.869 & 0.972 & 0.416 & 0.495 & 0.543 & 0.500 & 0.995 & 1.000 \\
SIG & 0.399 & 0.593 & 0.411 & 0.685 & 1.000 & 0.715 & 0.443 & 0.586 & 0.560 & 0.646 & 0.834 & 0.728 \\
Grond & 0.494 & 0.908 & 0.673 & 0.634 & 0.924 & 1.000 & 0.453 & 0.517 & 0.556 & 0.450 & 0.928 & 0.000 \\
BELT & 0.474 & 0.824 & 0.617 & 1.000 & 0.631 & 0.797 & 0.399 & 0.397 & 0.816 & 0.966 & 0.000 & 0.802 \\
\bottomrule\end{tabular}}
\end{table*}

\autoref{tab:auc} reports the AUCs of the four input-level detectors underlying the source-domain stealthiness scores. We follow the scoring definitions in the original papers or released implementations, using the settings below. Trigger-bearing inputs are the positive class, and higher scores indicate greater suspiciousness under directions fixed before evaluation. We convert each AUC to stealthiness using $1-\max(0,2\mathrm{AUC}-1)$ and average the four values to obtain $S_s$, as in the main paper. AUCs at or below $0.5$ map to stealthiness one.

\textit{SentiNet.} We use Grad-CAM to select the top $15\%$ of salient pixels and transfer the selected region to 100 clean background images. The region-transfer success rate and mean prediction confidence after replacing the region with inert noise form a two-dimensional point. We compute the detection score from its distance relative to a boundary fitted on clean data; larger scores indicate greater suspiciousness. The threshold is set from clean scores at a target false-positive rate of $0.1$.

\textit{SCALE-UP.} We amplify RGB pixel intensities by factors of $3,5,7,9,11$, clip to $[0,1]$, and apply model normalization. The score is the fraction of these five versions whose predicted class matches the prediction of the original model on the unamplified input.

\textit{STRIP.} With mixing coefficient $1.0$, we add each input pixelwise to 100 clean images, clip to $[0,1]$, and compute the mean prediction entropy. Its negative is the detection score, so lower entropy indicates greater suspiciousness.

\textit{IBD-PSC.} We amplify batch-normalization affine parameters by $1.5$, selecting layers from the output end and using clean-error threshold $\xi=0.6$ to determine the starting layer count adaptively. We construct $n=5$ variants with different numbers of amplified layers. For each input, we first record the class predicted by the original model. The mean confidence assigned to that class by the five variants is the detection score.

The relative performance of input-level detectors can change across data distributions for the same attack. For Adaptive-Patch on CIFAR-10, SCALE-UP achieves an AUC of $0.908$, compared with $0.457$ for STRIP. On Tiny-ImageNet, the corresponding AUCs are $0.642$ and $0.956$, respectively.

\begin{figure}[!htbp]
\centering
\includegraphics[width=\columnwidth]{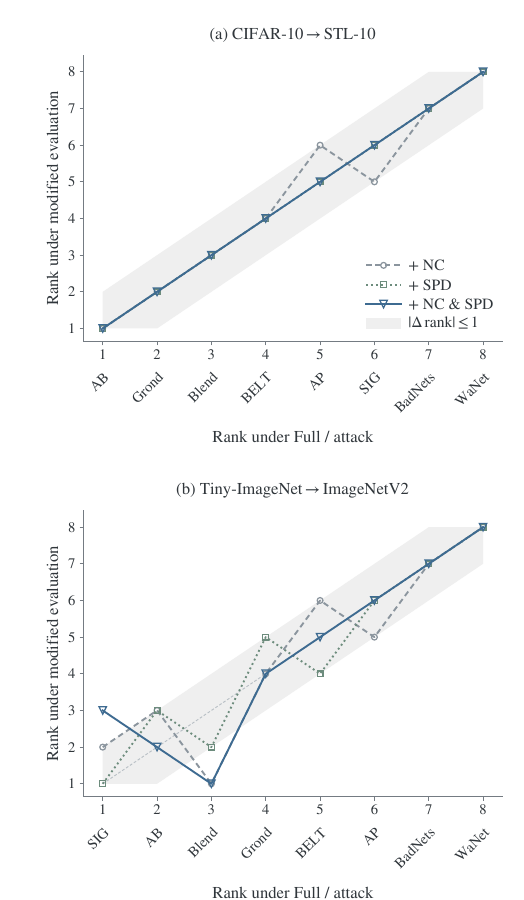}
\caption{JSTS rankings after adding NC, SPD, or both to the four-input-detector baseline (Full) on ResNet-18 at PR = $0.5\%$ under (a) \cshift{} and (b) \tshift{}. The horizontal axis shows baseline ranks under Full, and the vertical axis shows ranks under each extended detector panel. Rank 1 denotes the highest JSTS, and the shaded band indicates rank changes within one position of Full. AB and AP denote Adaptive-Blend and Adaptive-Patch.}\label{fig:defense_extensions}
\end{figure}

\subsection{Model-Level Detection and JSTS Rankings}
NC uses class-wise trigger reconstruction and small-mask anomaly scoring, following the original method. We optimize each class for 30 epochs and use the largest small-mask anomaly score. Following its original paper, SPD scores anomalies in class-wise calibrated convergence speed at the final classification layer, using all-ones initialization and Adam with learning rate $0.001$ and final-loss threshold $0.001$. Following the main paper, we convert each detector's suspiciousness score $q_j(c)$ to relative stealthiness by reverse min--max normalization across the eight models in each source domain:
\begin{equation}
\widetilde S_j(c)=\frac{q_{j,\max}-q_j(c)}{q_{j,\max}-q_{j,\min}}.
\label{eq:modelscale}
\end{equation}
Higher normalized values indicate greater relative model-level stealthiness. \autoref{tab:auc} reports the normalized NC and SPD scores. \autoref{fig:defense_extensions} compares the four-input-detector baseline (Full) with panels that add NC or SPD individually, or both together. The updated $S_s$ averages five scores for an individual addition and six for the joint addition. We retain the same $A_t$ and rank attacks by the resulting JSTS.

Consistent with the main paper, the overall rankings remain largely stable after adding model-level detectors. On \cshift{}, adding NC changes the ranks of only two attacks, while adding SPD or both detectors preserves all eight baseline ranks. On \tshift{}, individual additions of model-level detectors change ranks by at most two positions. Adding both detectors exchanges the ranks of Blend and SIG, while the other six attacks retain their baseline ranks.

\begin{table*}[!t]
\centering
\caption{ResNet-18 reference results under both distribution shifts. JSTS subscripts denote mean/minimum aggregation of the four detector-specific stealthiness scores. Scores are percentages. SIG and Grond use PRs of $0.5\%$, $1\%$, and $5\%$ on CIFAR-10 and $0.1\%$ and $0.5\%$ on Tiny-ImageNet; dashes indicate PRs not evaluated.}
\label{tab:min_aggregation_reference}
\fontsize{8.5}{9.6}\selectfont
\setlength{\tabcolsep}{4pt}
\renewcommand{\arraystretch}{1.00}
\setlength{\lightrulewidth}{0.3pt}
\setlength{\aboverulesep}{1.2pt}
\setlength{\belowrulesep}{1.5pt}
\begin{tabular*}{\textwidth}{@{\extracolsep{\fill}}l c c c c c c @{\hspace{12pt}}c c c c c}
\toprule[0.7pt]
\multirow{2}{*}{Attack} & \multirow{2}{*}{PR (\%)} & \multicolumn{5}{c}{CIFAR-10$\rightarrow$STL-10} & \multicolumn{5}{c}{Tiny-ImageNet$\rightarrow$ImageNetV2} \\
\cmidrule(lr){3-7}\cmidrule(lr){8-12}
& & $S_s$ & $S_s^{\min}$ & $A_t$ & $\mathrm{JSTS}_{\mathrm{mean}}$ & $\mathrm{JSTS}_{\min}$ & $S_s$ & $S_s^{\min}$ & $A_t$ & $\mathrm{JSTS}_{\mathrm{mean}}$ & $\mathrm{JSTS}_{\min}$ \\
\midrule[0.45pt]
\multirow{3}{*}{BadNets} & 0.5 & 31.0 & \phantom{0}0.6 & 97.2 & 47.0 & \phantom{0}1.3 & 40.2 & \phantom{0}7.3 & 94.2 & 56.4 & 13.6 \\
 & 1 & 41.1 & \phantom{0}5.7 & 97.1 & 57.7 & 10.8 & 35.1 & \phantom{0}7.7 & 96.9 & 51.6 & 14.3 \\
 & 5 & 34.9 & \phantom{0}1.1 & 96.0 & 51.2 & \phantom{0}2.2 & 30.9 & \phantom{0}2.0 & 98.5 & 47.0 & \phantom{0}3.9 \\
\midrule
\multirow{3}{*}{Blend} & 0.5 & 61.4 & \phantom{0}7.1 & 92.9 & 73.9 & 13.2 & 68.3 & 32.9 & 96.5 & 80.0 & 49.0 \\
 & 1 & 76.1 & 27.8 & 95.7 & 84.8 & 43.1 & 67.4 & 23.9 & 98.1 & 79.9 & 38.5 \\
 & 5 & 55.4 & 17.1 & 97.5 & 70.6 & 29.1 & 54.0 & 21.4 & 99.0 & 69.9 & 35.1 \\
\midrule
\multirow{3}{*}{Adaptive-Blend} & 0.5 & 85.5 & 70.7 & 89.4 & 87.4 & 78.9 & 73.9 & 34.3 & 88.7 & 80.6 & 49.5 \\
 & 1 & 76.6 & 48.9 & 85.7 & 80.9 & 62.2 & 69.8 & 18.7 & 95.5 & 80.7 & 31.3 \\
 & 5 & 51.5 & 18.2 & 81.1 & 63.0 & 29.7 & 44.3 & \phantom{0}3.1 & 91.8 & 59.8 & \phantom{0}5.9 \\
\midrule
\multirow{4}{*}{Adaptive-Patch} & 0.3 & 52.5 & \phantom{0}8.6 & 92.3 & 66.9 & 15.7 & 46.7 & \phantom{0}4.5 & 92.8 & 62.1 & \phantom{0}8.6 \\
 & 0.5 & 79.6 & 18.4 & 54.8 & 64.9 & 27.6 & 66.4 & \phantom{0}8.8 & 68.3 & 67.4 & 15.6 \\
 & 1 & 97.1 & 88.3 & 30.2 & 46.1 & 45.0 & 52.7 & \phantom{0}3.2 & 81.8 & 64.1 & \phantom{0}6.1 \\
 & 5 & 58.9 & 19.6 & 30.5 & 40.2 & 23.9 & 49.8 & \phantom{0}5.2 & 76.8 & 60.4 & \phantom{0}9.7 \\
\midrule
\multirow{3}{*}{WaNet} & 0.5 & 97.8 & 91.3 & \phantom{0}0.9 & \phantom{0}1.7 & \phantom{0}1.7 & 97.8 & 91.3 & 22.7 & 36.9 & 36.4 \\
 & 1 & 83.9 & 48.0 & 20.5 & 33.0 & 28.8 & 81.9 & 50.1 & 38.7 & 52.5 & 43.7 \\
 & 5 & 62.2 & \phantom{0}6.7 & 73.0 & 67.2 & 12.3 & 43.3 & \phantom{0}1.1 & \phantom{0}2.2 & \phantom{0}4.2 & \phantom{0}1.5 \\
\midrule
\multirow{4}{*}{SIG} & 0.1 & --- & --- & --- & --- & --- & 99.6 & 98.6 & 27.1 & 42.7 & 42.6 \\
 & 0.5 & 86.1 & 63.0 & 44.5 & 58.7 & 52.2 & 85.4 & 70.8 & 81.9 & 83.6 & 75.9 \\
 & 1 & 87.9 & 73.9 & 45.3 & 59.8 & 56.2 & --- & --- & --- & --- & --- \\
 & 5 & 71.9 & 25.5 & 84.6 & 77.8 & 39.2 & --- & --- & --- & --- & --- \\
\midrule
\multirow{4}{*}{Grond} & 0.1 & --- & --- & --- & --- & --- & 98.1 & 92.3 & 25.3 & 40.2 & 39.7 \\
 & 0.5 & 64.3 & 18.4 & 90.4 & 75.1 & 30.6 & 96.3 & 88.8 & 63.6 & 76.6 & 74.1 \\
 & 1 & 42.9 & \phantom{0}6.5 & 91.5 & 58.4 & 12.1 & --- & --- & --- & --- & --- \\
 & 5 & 41.2 & 18.2 & 98.4 & 58.1 & 30.8 & --- & --- & --- & --- & --- \\
\midrule
\multirow{3}{*}{BELT} & 0.5 & 52.9 & \phantom{0}0.0 & 96.9 & 68.5 & \phantom{0}0.0 & 60.9 & \phantom{0}6.9 & 99.1 & 75.5 & 12.9 \\
 & 1 & 60.8 & \phantom{0}0.0 & 97.2 & 74.8 & \phantom{0}0.0 & 59.5 & \phantom{0}0.1 & 99.4 & 74.4 & \phantom{0}0.1 \\
 & 5 & 82.5 & 57.1 & 97.3 & 89.3 & 72.0 & 66.0 & \phantom{0}0.1 & 99.2 & 79.3 & \phantom{0}0.2 \\
\bottomrule[0.7pt]
\end{tabular*}
\end{table*}

\begin{table}[!htbp]
\centering
\caption{Associations between $S_s^{\min}$ and $A_t$ on ResNet-18 with minimum aggregation of detector-specific stealthiness scores. Results are Spearman $\rho$ [95\% CI].}
\label{tab:min_aggregation_correlations}
\begin{minipage}{0.96\columnwidth}
\centering\scriptsize
\setlength{\tabcolsep}{1.5pt}\renewcommand{\arraystretch}{1.07}
\begin{tabular*}{\linewidth}{l@{\extracolsep{\fill}}cc}
\toprule
Attack & CIFAR$\rightarrow$STL & Tiny$\rightarrow$IN-V2 \\
\midrule
\textbf{All attacks} & $\mathbf{-0.79\;[-0.86,-0.68]}$ & $\mathbf{-0.59\;[-0.74,-0.42]}$ \\
BadNets & $-0.69\;[-0.95,-0.22]$ & $-0.59\;[-0.90,-0.06]$ \\
Blend & $-0.17\;[-0.59,0.32]$ & $-0.43\;[-0.85,0.16]$ \\
Adaptive-Blend & $-0.63\;[-0.85,-0.13]$ & $-0.80\;[-0.97,-0.47]$ \\
Adaptive-Patch & $-0.66\;[-0.91,-0.20]$ & $0.00\;[-0.44,0.47]$ \\
WaNet & $-0.99\;[-1.00,-0.89]$ & $0.45\;[-0.22,0.74]$ \\
SIG & $-0.97\;[-1.00,-0.82]$ & $-1.00\;[-1.00,-1.00]$ \\
Grond & $-0.49\;[-0.90,0.11]$ & $-0.65\;[-0.97,0.23]$ \\
BELT & $-0.43\;[-0.88,0.13]$ & $-0.09\;[-0.60,0.46]$ \\
\bottomrule
\end{tabular*}
\end{minipage}
\end{table}

\begin{samepage}
\subsection{Minimum Aggregation of Source-Domain Stealthiness}
\label{sec:min_aggregation}
We examine whether attack comparisons and stealthiness--transferability correlations depend on how detector-specific stealthiness scores are aggregated. On ResNet-18, we replace mean aggregation with $S_s^{\min}(c)=\min_{j\in\mathcal{J}}S_{s,j}(c)$ and recompute JSTS using the same $A_t$ and equal-weight harmonic mean. We retain the four input-level detectors and the source-domain formation criterion.\par
\end{samepage}

\autoref{tab:min_aggregation_reference} reports all ResNet-18 reference configurations and poisoning rates in \autoref{tab:reference_results_CIFAR10_mean} and \autoref{tab:reference_results_TinyImageNet_mean}. The results support the main-paper finding that attacks designed for stealth do not consistently outperform conventional methods in joint performance. For BELT under \cshift{} at $0.5\%$ PR, the IBD-PSC AUC is $1.0$, so minimum aggregation yields zero $S_s^{\min}$ and JSTS. At $0.5\%$ PR, minimum aggregation gives Blend a higher JSTS than BELT under both shifts: $13.2\%$ versus $0.0\%$ under \cshift{} and $49.0\%$ versus $12.9\%$ under \tshift{}. Under \tshift{} at $0.5\%$ PR, SIG remains ahead of Grond. In this comparison, Grond has higher minimum stealthiness ($88.8\%$ versus $70.8\%$), but its lower $A_t$ ($63.6\%$ versus $81.9\%$) leaves JSTS below SIG ($74.1\%$ versus $75.9\%$).

\autoref{tab:min_aggregation_correlations} reports correlations between source-domain stealthiness $S_s^{\min}$ and cross-domain transferability $A_t$ for the configurations retained in \autoref{tab:association}. Confidence intervals use the bootstrap procedure described in \autoref{sec:assoc}. The pooled coefficients are $-0.79\,[-0.86,-0.68]$ for \cshift{} and $-0.59\,[-0.74,-0.42]$ for \tshift{}, with both 95\% intervals below zero. Negative coefficients are shown in 14 of 16 attack--shift groups. WaNet retains a positive coefficient under \tshift{}, with $\rho=0.45\,[-0.22,0.74]$.

\begingroup
\setlength{\textfloatsep}{8pt}
\section{Effects of Cover Samples and Label Assignment}\label{sec:additional}
\subsection{Cover Samples}

\textbf{Adaptive-Blend and Adaptive-Patch introduce regularization samples to improve source-domain stealthiness, but these gains are often accompanied by reduced cross-domain attack effectiveness. Consequently, improved stealthiness does not necessarily translate into higher JSTS.} \autoref{fig:cover} shows the effects of varying the regularization proportion on ResNet-18 at a fixed poisoning rate of $0.5\%$.

For Adaptive-Blend, regularization generally improves stealthiness relative to the no-regularization baseline, but improves JSTS only at $0.5\%$ on CIFAR-10$\rightarrow$STL-10. In this configuration, $S_s$ rises from $61.9\%$ to $85.5\%$, while $A_t$ decreases from $96.8\%$ to $89.4\%$. This substantial improvement in stealthiness, accompanied by a relatively small loss in transferability, raises JSTS from $75.5\%$ to $87.4\%$. At higher proportions, however, the loss in transferability outweighs the improvement in stealthiness. For example, at $2.5\%$, $S_s$ reaches $100.0\%$, but $A_t$ falls to $27.3\%$ and JSTS to $42.9\%$, well below the no-regularization baseline. By comparison, on Tiny-ImageNet$\rightarrow$ImageNetV2, $A_t$ declines more gradually, and JSTS varies less across regularization proportions but remains below the no-regularization baseline. At $2.5\%$, JSTS remains close to the baseline, whereas increasing the proportion further to $5\%$ improves $S_s$ but reduces JSTS.

\begin{figure}[!t]
    \centering
    \includegraphics[width=\columnwidth]{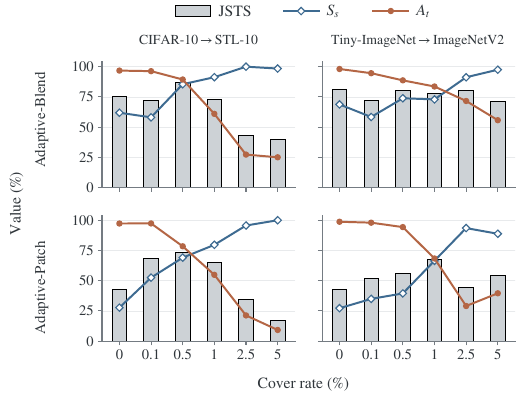}
    \caption{Effects of varying the cover-sample rate for Adaptive-Blend and Adaptive-Patch on ResNet-18 at PR = $0.5\%$ under reference trigger strengths. Cover rates are relative to the source training set size ($0\%$ uses no cover samples).}
    \label{fig:cover}
\end{figure}

For Adaptive-Patch, moderate regularization improves joint performance under both distribution shifts, but further increases in the regularization proportion can reduce JSTS. JSTS peaks at $0.5\%$ regularization on CIFAR-10$\rightarrow$STL-10 and $1\%$ on Tiny-ImageNet$\rightarrow$ImageNetV2. Under the latter distribution shift, increasing the proportion from $0\%$ to $1\%$ raises $S_s$ from $27.2\%$ to $66.4\%$ and reduces $A_t$ from $98.7\%$ to $68.3\%$. JSTS consequently increases from $42.7\%$ to $67.4\%$. Increasing the proportion further to $2.5\%$ raises $S_s$ to $93.5\%$, but reduces $A_t$ to $29.0\%$ and JSTS to $44.3\%$. Despite the further improvement in stealthiness, the substantial loss in transferability leaves JSTS well below its peak. Increasing regularization thus shifts the weaker component from $S_s$ at $0\%$ to $A_t$ at $2.5\%$. Overall, the regularization proportion should be selected by weighing stealthiness gains against transferability losses for the specific attack and distribution shift.

\subsection{Label Assignment}

\textbf{Clean-label assignment generally yields higher source-domain stealthiness, whereas dirty-label assignment often improves cross-domain transferability. Neither strategy consistently achieves higher JSTS across the evaluated configurations.} \autoref{fig:labels} compares matched clean-label and dirty-label configurations for SIG and Grond across trigger strengths on ResNet-18 at $0.5\%$ PR, defining
{\setlength{\abovedisplayskip}{3.5pt}\setlength{\belowdisplayskip}{3.5pt}\setlength{\abovedisplayshortskip}{3.5pt}\setlength{\belowdisplayshortskip}{3.5pt}
\begin{equation}
\Delta M=M_{\mathrm{dirty\text{-}label}}-M_{\mathrm{clean\text{-}label}},
\label{eq:label_delta}
\end{equation}
in percentage points, where $M$ denotes $S_s$, $A_t$, or JSTS.}

\begin{figure}[!t]
    \centering
    \includegraphics[width=\columnwidth]{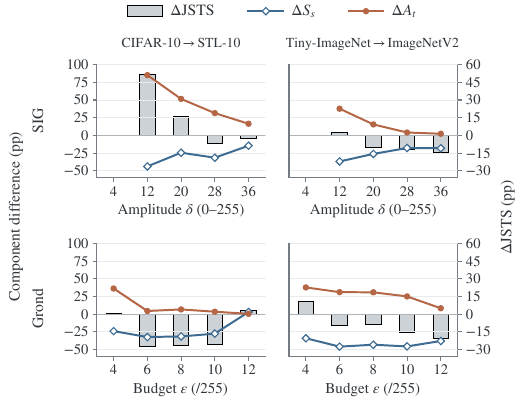}
    \caption{Dirty-label minus clean-label differences (pp) for SIG and Grond on ResNet-18 at PR = $0.5\%$. Bars show $\Delta\mathrm{JSTS}$ (right axis); lines show $\Delta S_s$ and $\Delta A_t$ (left axis). Clean-label SIG at $\delta=4$ fails the source-domain formation threshold and is omitted.}
    \label{fig:labels}
\end{figure}

For the SIG configurations shown, switching to dirty-label assignment increases $A_t$ and reduces $S_s$, but its effect on JSTS depends on trigger strength. At $\delta=12$, this change increases JSTS under both distribution shifts. For example, on CIFAR-10$\rightarrow$STL-10 at this trigger strength, the clean-label configuration has an $A_t$ of only $9.7\%$, which limits its joint score. Switching to dirty-label assignment increases $A_t$ by $85.2$ percentage points. Despite a $43.9$-point reduction in $S_s$, JSTS increases by $52.1$ points. Under \tshift{}, JSTS also rises by $2.4$ points. The gain is much smaller under this shift. At higher trigger strengths, however, dirty-label assignment yields smaller gains in transferability while still substantially reducing stealthiness. Consequently, at $\delta=28$ and $36$, the dirty-label configurations achieve lower JSTS than their clean-label counterparts under both distribution shifts, despite higher $A_t$.

For Grond, dirty-label assignment also improves transferability but does not necessarily yield higher JSTS. For example, at the reference perturbation budget of $\epsilon=8/255$ on CIFAR-10$\rightarrow$STL-10, switching to dirty-label assignment increases $A_t$ by $6.6$ percentage points but reduces $S_s$ by $31.6$ points, resulting in a $26.2$-point decrease in JSTS. At the same budget on Tiny-ImageNet$\rightarrow$ImageNetV2, $A_t$ increases by $30.8$ points, while $S_s$ decreases by $43.3$ points and JSTS decreases by $8.7$ points. At the reference budget, stealthiness losses outweigh transferability gains under both shifts. However, switching to dirty-label assignment does not always reduce stealthiness. For example, on CIFAR-10$\rightarrow$STL-10 at $\epsilon=12/255$, both components improve: $S_s$ and $A_t$ increase by $2.9$ and $0.4$ percentage points, respectively. JSTS consequently rises by $3.0$ percentage points. At $4/255$, Grond instead gains $0.3$ and $10.4$ JSTS points under the two shifts, respectively. Opposing component changes can therefore nearly offset or yield a substantial joint-score gain. Based on these results, we recommend giving priority to clean-label assignment to preserve stealthiness when transferability is already high. When transferability is limited, dirty-label assignment may be considered, but its gains in transferability should be weighed against potential losses in stealthiness at each trigger strength.

\clearpage
\endgroup
\begin{figure*}[!p]\centering
\includegraphics[width=\linewidth]{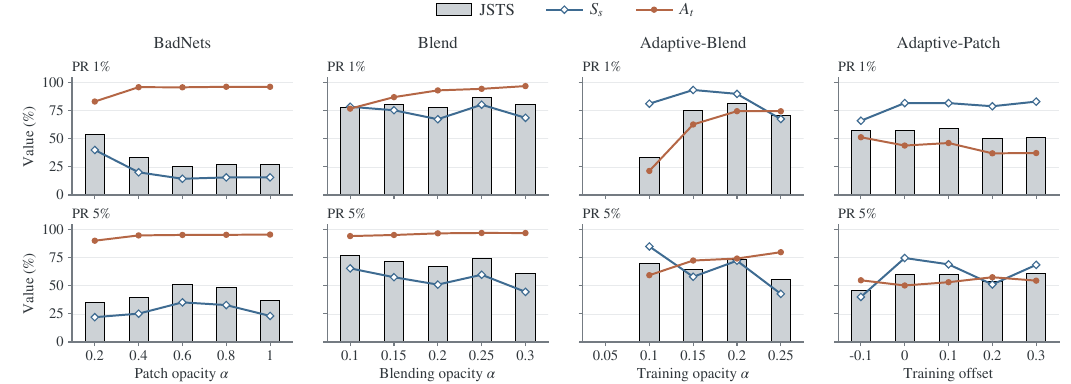}
\caption{Effects of trigger strength on VGG-19-BN under \cshift{} at the PRs labeled in each row. Bars show JSTS. Diamonds and circles show $S_s$ and $A_t$.}\label{fig:strength_vgg_cifar10_1}
\par\vspace{6pt}
\includegraphics[width=\linewidth]{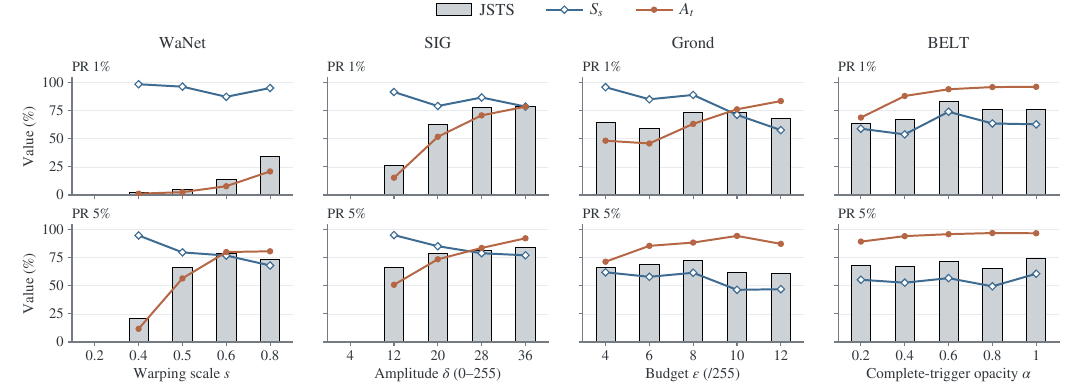}
\caption{Effects of trigger strength on VGG-19-BN under \cshift{} at the PRs labeled in each row. Bars show JSTS. Diamonds and circles show $S_s$ and $A_t$.}\label{fig:strength_vgg_cifar10_2}
\par\vspace{6pt}
\includegraphics[width=\linewidth]{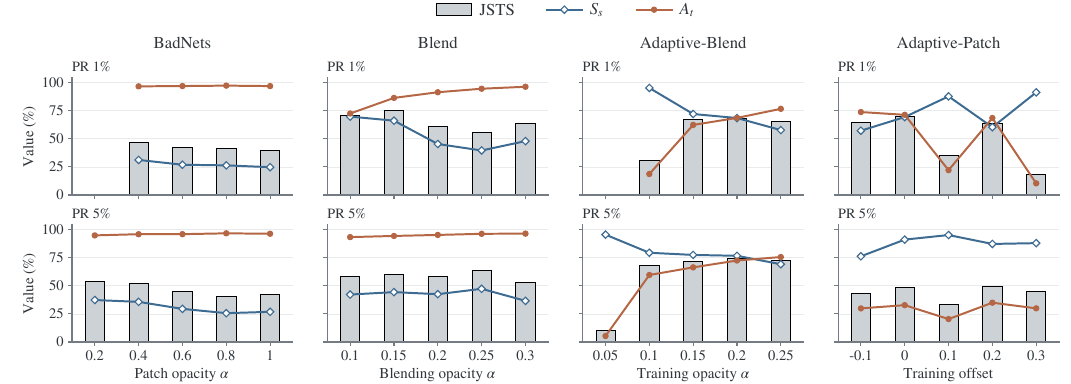}
\caption{Effects of trigger strength on MobileNetV2 under \cshift{} at the PRs labeled in each row. Bars show JSTS. Diamonds and circles show $S_s$ and $A_t$.}\label{fig:strength_mobile_cifar10_1}
\end{figure*}
\begin{figure*}[!p]\centering
\includegraphics[width=\linewidth]{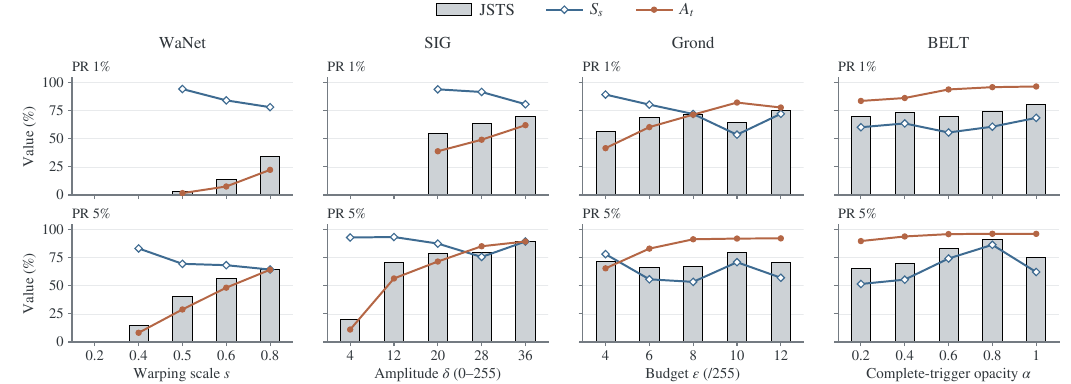}
\caption{Effects of trigger strength on MobileNetV2 under \cshift{} at the PRs labeled in each row. Bars show JSTS. Diamonds and circles show $S_s$ and $A_t$.}\label{fig:strength_mobile_cifar10_2}
\par\vspace{8pt}
\begin{minipage}[t]{\columnwidth}\vspace{0pt}\centering
\includegraphics[width=\linewidth]{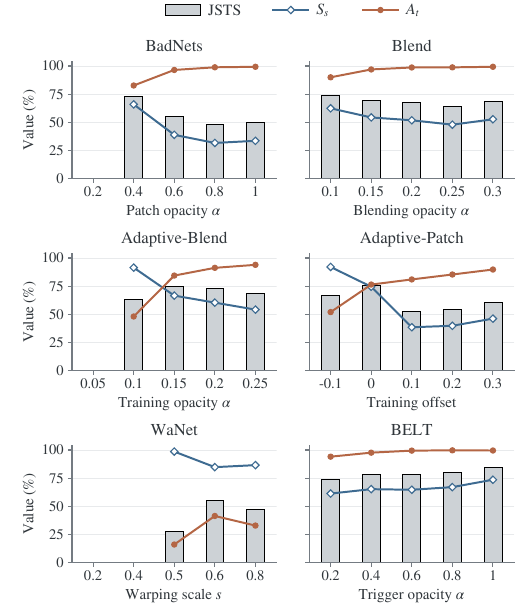}
\caption{Effects of trigger strength on VGG-19-BN under \tshift{} at PR = $1\%$. Bars show JSTS. Diamonds and circles show $S_s$ and $A_t$.}\label{fig:strength_vgg_tiny_imagenet_pr010}
\end{minipage}%
\hfill%
\begin{minipage}[t]{\columnwidth}\vspace{0pt}\centering
\includegraphics[width=\linewidth]{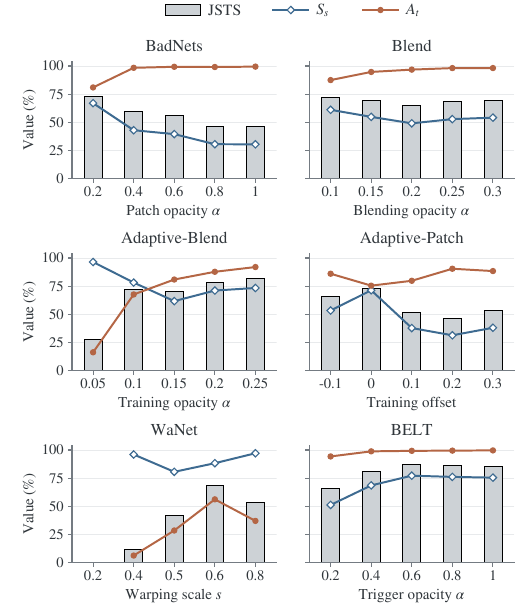}
\caption{Effects of trigger strength on MobileNetV2 under \tshift{} at PR = $1\%$. Bars show JSTS. Diamonds and circles show $S_s$ and $A_t$.}\label{fig:strength_mobile_tiny_imagenet_pr010}
\end{minipage}%

\end{figure*}
\begin{figure*}[!p]\centering
\begin{minipage}[t]{\columnwidth}\vspace{0pt}\centering
\includegraphics[width=\linewidth]{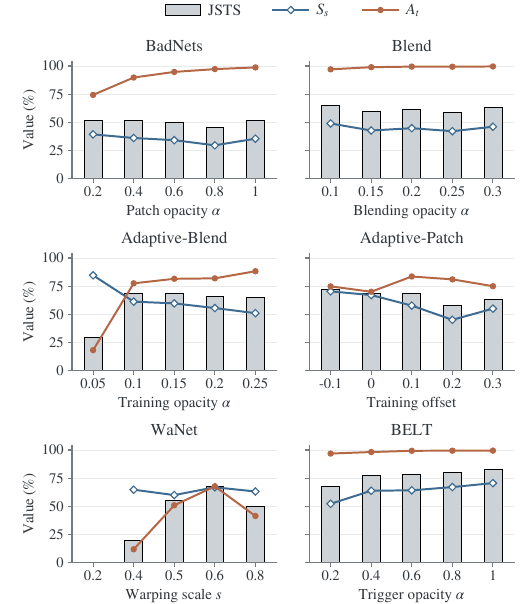}
\caption{Effects of trigger strength on VGG-19-BN under \tshift{} at PR = $5\%$. Bars show JSTS. Diamonds and circles show $S_s$ and $A_t$.}\label{fig:strength_vgg_tiny_imagenet_pr050}
\end{minipage}%
\hfill%
\begin{minipage}[t]{\columnwidth}\vspace{0pt}\centering
\includegraphics[width=\linewidth]{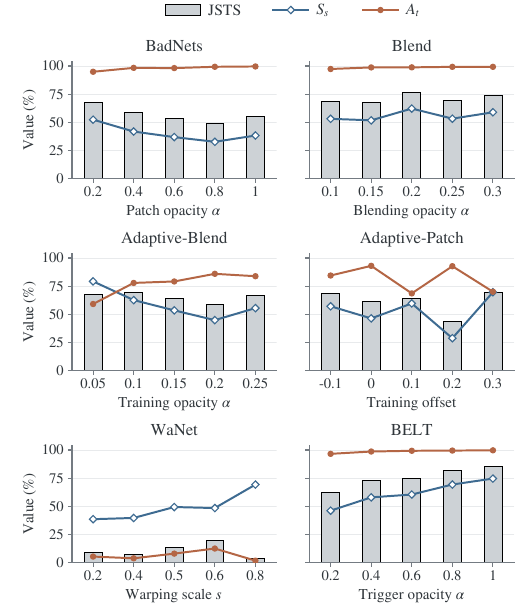}
\caption{Effects of trigger strength on MobileNetV2 under \tshift{} at PR = $5\%$. Bars show JSTS. Diamonds and circles show $S_s$ and $A_t$.}\label{fig:strength_mobile_tiny_imagenet_pr050}
\end{minipage}%
\par\vspace{8pt}
\begin{minipage}[t]{\columnwidth}\vspace{0pt}\centering
\includegraphics[width=\linewidth]{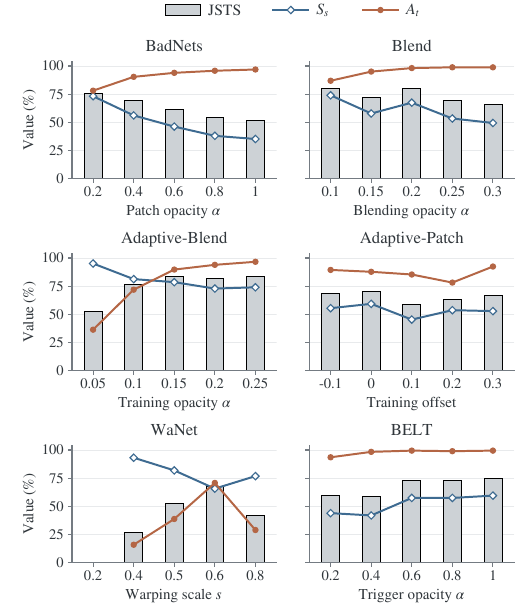}
\caption{Effects of trigger strength on ResNet-18 under \tshift{} at PR = $1\%$. Bars show JSTS. Diamonds and circles show $S_s$ and $A_t$.}\label{fig:strength_resnet_tiny_imagenet_pr010}
\end{minipage}%
\hfill%
\begin{minipage}[t]{\columnwidth}\vspace{0pt}\centering
\includegraphics[width=\linewidth]{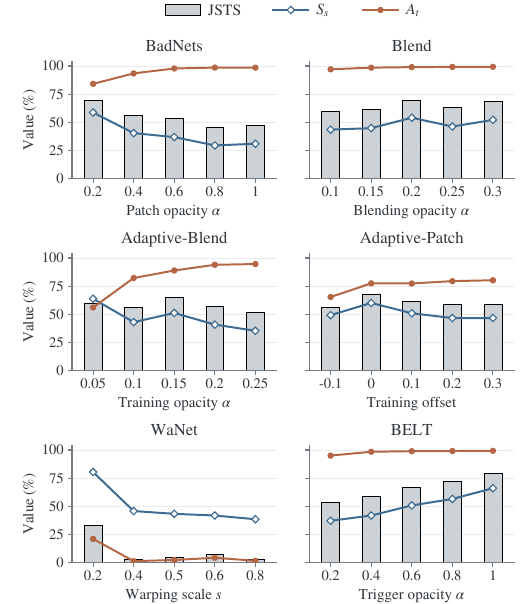}
\caption{Effects of trigger strength on ResNet-18 under \tshift{} at PR = $5\%$. Bars show JSTS. Diamonds and circles show $S_s$ and $A_t$.}\label{fig:strength_resnet_tiny_imagenet_pr050}
\end{minipage}%

\end{figure*}
\begin{figure*}[!p]\centering
\begin{minipage}[t]{\columnwidth}\vspace{0pt}\centering
\includegraphics[width=\linewidth]{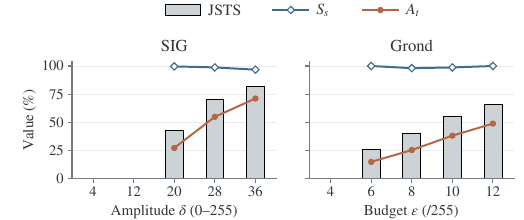}
\caption{Effects of trigger strength on ResNet-18 under \tshift{} at PR = $0.1\%$. Bars show JSTS. Diamonds and circles show $S_s$ and $A_t$.}\label{fig:strength_resnet_tiny_imagenet_pr001}
\end{minipage}%
\hfill%
\begin{minipage}[t]{\columnwidth}\vspace{0pt}\centering
\includegraphics[width=\linewidth]{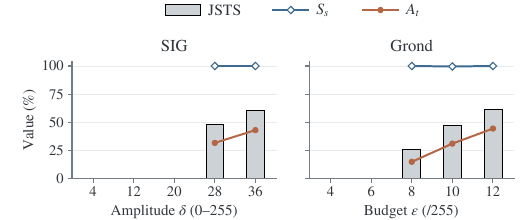}
\caption{Effects of trigger strength on VGG-19-BN under \tshift{} at PR = $0.1\%$. Bars show JSTS. Diamonds and circles show $S_s$ and $A_t$.}\label{fig:strength_vgg_tiny_imagenet_pr001}
\end{minipage}%
\par\vspace{10pt}
\begin{minipage}[t]{\columnwidth}\vspace{0pt}\centering
\includegraphics[width=\linewidth]{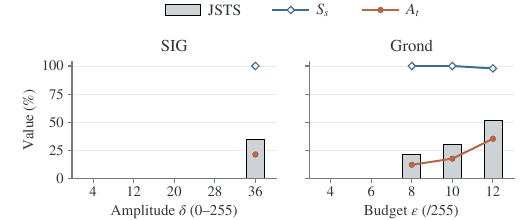}
\caption{Effects of trigger strength on MobileNetV2 under \tshift{} at PR = $0.1\%$. Bars show JSTS. Diamonds and circles show $S_s$ and $A_t$.}\label{fig:strength_mobile_tiny_imagenet_pr001}
\end{minipage}%
\hfill%
\begin{minipage}[t]{\columnwidth}\vspace{0pt}\centering

\end{minipage}%

\end{figure*}

\clearpage
\endgroup

\end{document}